\documentclass[11pt]{article}
\usepackage{geometry}
\usepackage{amsmath, amssymb, amsthm}
\usepackage{graphicx}
\usepackage{bm}
\usepackage[linesnumbered,ruled]{algorithm2e}
\usepackage{fullpage}
\usepackage{mathtools}
\usepackage{url}
\newtheorem{theorem}{Theorem}[section]
\newtheorem{lemma}{Lemma}[section]
\newtheorem{claim}{Claim}[section]

\title{Hardness of the Bounded-Cost Dynamic Flow Problem in a Fixed Graph}
\author{Naoyuki Kamiyama\thanks{This work was 
supported by JSPS KAKENHI Grant Number JP24K14825.}
}
\date{Graduate School of Informatics\\ 
Kyoto University \\ 
Kyoto, Japan \\
\url{kamiyama@amp.i.kyoto-u.ac.jp}}

\begin{document}

\maketitle

\begin{abstract}
The bounded-cost dynamic flow problem is defined on  
a dynamic network with 
arc costs, a single source, and a single sink.
The goal is 
to determine 
whether a prescribed amount of flow can 
be sent from the source to the 
sink 
by a given deadline without exceeding a given cost budget. 
Klinz and Woeginger proved that this problem is NP-hard but 
left its computational complexity open when 
the underlying graph is fixed.
We settle this open problem
by proving that 
the bounded-cost dynamic flow problem is 
PP-hard
even when the underlying graph is fixed. 
\end{abstract}

\section{Introduction} 

A dynamic network is a directed
graph whose arcs have capacities and transit times.
A dynamic network flow, which was introduced by Ford and
Fulkerson~\cite{FordF58,FordF62}, 
specifies the amount of flow
dispatched along each arc at each time
(see, e.g., \cite{Skutella09} for an introduction to dynamic flows).

One of the fundamental problems in a dynamic network 
is the quickest transshipment problem.
This problem is defined on
a dynamic network with multiple sources and multiple sinks, and 
the goal is to send all the supplies 
from the sources to the sinks as quickly as possible. 
The quickest transshipment problem
can be solved in polynomial time~\cite{HoppeT00,Kamiyama26,SchloterS17,SchloterST22}. 

The bounded-cost dynamic flow problem is defined on  
a dynamic network with 
arc costs, a single source, and a single sink.
The goal of this problem is 
to determine 
whether a prescribed amount of flow can be sent from the source to the 
sink by a given deadline without
exceeding a given cost budget.
Klinz and Woeginger~\cite{KlinzW04} proved that this problem is NP-hard but  
left the computational complexity of this problem open when 
the underlying graph is fixed, i.e., the size of the input graph is 
constant.
A special case can be solved in polynomial time~\cite{Kamiyama25}. 
However, the computational complexity of 
the bounded-cost dynamic flow problem
in a fixed graph has been open.

In this paper, we settle the above open problem by proving that 
the bounded-cost dynamic flow problem is 
PP-hard
even when the underlying graph is fixed. 

\paragraph{AI disclosure.}
The proof in this paper was obtained 
by using GPT-6 Astra, 
GPT-6 Sol, and GPT-5.6 Sol.
The author independently verified 
the mathematical correctness and 
reorganized the proof.
ChatGPT was also used for proofreading.
The author 
takes full responsibility for the 
correctness and content of this paper.

\section{Preliminaries}

Let $\mathbb{R}$, $\mathbb{R}_+$, $\mathbb{Z}$, 
$\mathbb{Z}_+$, and $\mathbb{N}$ denote     
the sets of  
real numbers, 
non-negative real numbers, integers, non-negative integers, 
and 
positive integers, 
respectively. 
Furthermore, we define $\mathbb{S} \coloneqq \{-1,1\}$. 
For each integer $z \in \mathbb{N}$, 
we define 
$[z] \coloneqq \{1,2,\dots,z\}$.
Define 
$[0] \coloneqq \emptyset$.
For each integer $z \in \mathbb{Z}_+$, 
we define 
$[z]_0 \coloneqq \{0,1,\dots,z\}$.
Define 
$[z]_0 \coloneqq \emptyset$ for each integer $z \in \mathbb{Z}$
such that $z < 0$. 

For each function $\eta \colon \mathbb{Z} \to \mathbb{R}$ and 
each finite subset $X \subseteq \mathbb{Z}$,  
we define 
$\eta(X) := \sum_{e \in X}\eta(e)$.
For each finite set $X$, each vector $x \in \mathbb{R}^X$, and
each subset $Y \subseteq X$, 
we define 
$x(Y) := \sum_{e \in Y}x_e$.
For each finite set $X$ and each 
pair of vectors $x,y \in \mathbb{R}^X$, 
we define $\langle x,y \rangle := \sum_{e \in X}x_ey_e$. 
For each condition ${\sf L}$,
we define ${\bf 1}_{\{{\sf L}\}}$ 
as $1$ (resp.\ $0$) if 
${\sf L}$ holds (resp.\ ${\sf L}$ does not hold).

The \emph{bounded-cost dynamic flow problem} is defined as follows.
In this problem, we are given a finite directed graph 
$D=(V,A)$ and vertices $s^+,s^- \in V$ such that $s^+ \neq s^-$.
Furthermore,
we are given 
a capacity function ${\bf cap} \colon A \to \mathbb{Z}_+$, 
a transit-time function 
$\tau \colon A \to \mathbb{Z}_+$, 
a cost function ${\bf cost} \colon A \to \mathbb{Z}_+$, 
a time limit ${\rm \Theta} \in \mathbb{Z}_+$, 
a target flow value $F \in \mathbb{Z}_+$, and 
a budget $B \in \mathbb{Z}_+$. 

For each function $f \colon A \times [\Theta]_0 \to \mathbb{R}_+$, 
each vertex $v \in V$, and each integer $\theta \in [\Theta]_0$, 
we define 
\begin{equation*}
\partial f(v, \theta) := 
\sum_{a \in {\rm out}(v)}\sum_{i \in [\theta]_0} f(a,i)
-
\sum_{a \in {\rm in}(v)}\sum_{i \in [\theta - \tau(a)]_0} f(a,i),
\end{equation*}
where ${\rm out}(v)$ (resp.\ ${\rm in}(v)$) 
represents the set of 
arcs in $A$ leaving (resp.\ entering) $v$.
In addition, 
for each function $f \colon A \times [\Theta]_0 \to \mathbb{R}_+$, 
we define 
\begin{equation*}
{\bf Cost}(f) \coloneqq
\sum_{a \in A}\sum_{\theta \in [\Theta]_0} {\bf cost}(a) \cdot f(a,{\rm \theta}). 
\end{equation*}
A function $f \colon A \times [\Theta]_0 \to \mathbb{R}_+$ 
is called a \emph{feasible dynamic flow} in 
$D$ if 
it satisfies the following conditions. 
\begin{description}
\setlength{\parskip}{0mm} 
\setlength{\itemsep}{1.2mm} 
\item[(D1)]
Let $a$ and $\theta$ be an arc in $A$ and an integer in $[\Theta]_0$, respectively. 
\begin{itemize}
\setlength{\parskip}{0mm} 
\setlength{\itemsep}{1.2mm} 
\item
If $\theta \le {\rm \Theta} - \tau(a)$, then 
$f(a, \theta) \le {\bf cap}(a)$.
\item
If $\theta > {\rm \Theta} - \tau(a)$, then 
$f(a, \theta) = 0$.
\end{itemize}
\item[(D2)]
For every vertex $v \in V \setminus \{s^+,s^-\}$ and 
every integer $\theta \in [\Theta]_0$, 
we have 
$\partial f(v,{\rm \theta}) \le 0$. 
\item[(D3)]
For every vertex $v \in V \setminus \{s^+,s^-\}$, 
we have $\partial f(v,{\rm \Theta}) = 0$. 
\item[(D4)]
$\partial f(s^+,{\rm \Theta}) \ge F$. 
\end{description}
We define ${\cal F}$ as the set of feasible dynamic flows in $D$. 
In what follows, we assume that 
${\cal F} \neq \emptyset$. 
Notice that we can determine whether ${\cal F} \neq \emptyset$ 
in polynomial time~\cite{HoppeT00}. 

The goal of the bounded-cost dynamic flow problem is 
to determine whether there exists an element $f \in {\cal F}$ 
such that 
${\bf Cost}(f) \le B$. 
In this paper, we consider 
the bounded-cost dynamic flow problem in a \emph{fixed graph}, 
i.e., we consider the case where the size of $D$ is constant. 
Notice that, in this case, the input size of an instance 
depends only on the numerical input data that 
are encoded in binary. 

\section{Main Result} 

The complexity class ${\rm PP}$ is the class of decision problems for which 
there exists a probabilistic polynomial-time 
Turing machine that accepts every YES-instance 
with probability
greater than $1/2$ and 
accepts every NO-instance with probability at most $1/2$~\cite{Gill77}.
It is known that 
${\rm NP}$ is a subset of ${\rm PP}$~\cite{Gill77}.

The following theorem is the main result of this paper.

\begin{theorem} \label{thm:fixed-graph-pp-hardness}
The bounded-cost dynamic flow problem in a fixed graph
is {\rm PP-hard}.  
\end{theorem} 

We prove Theorem~\ref{thm:fixed-graph-pp-hardness} by a reduction from 
the problem {\sc MajoritySat}, which is defined as follows.
We are given a 
set ${\bf Var}$ of 
$n$ variables 
and 
a set ${\cal C}$ of $m$ clauses, where $n,m$ are positive integers.
Define $\overline{\bf Var}$ as the set of negations 
of the variables in ${\bf Var}$.
Each clause is a non-empty subset of 
${\bf Var} \cup \overline{\bf Var}$.
A \emph{solution} to the instance 
$({\bf Var},{\cal C})$
is a function $\phi \colon {\bf Var} \to \mathbb{S}$ such that
at least one element in each clause 
is $1$ under $\phi$, where we define the 
negation of $1$ (resp.\ $-1$) as 
$-1$ (resp.\ $1$).
Define 
$\# {\rm SAT}({\bf Var},{\cal C})$ as the number of 
solutions to $({\bf Var},{\cal C})$. 
Then the goal of {\sc MajoritySat}
is to determine 
whether 
$\# {\rm SAT}({\bf Var},{\cal C}) > 2^{n-1}$.
Gill~\cite{Gill77} 
and Simon~\cite{Simon75} 
proved that 
{\sc MajoritySat} 
is {\rm PP}-complete.

In the next subsection, we give the proof strategy of 
Theorem~\ref{thm:fixed-graph-pp-hardness}.
The lemmas stated in the next subsection are proved in the subsequent
sections.
\subsection{Proof strategy}

In what follows, we assume 
that we are given an instance $({\bf Var}, {\cal C})$ 
of {\sc MajoritySat}. 
Without loss of generality, we assume that, 
for each variable $\nu \in {\bf Var}$, 
every clause in ${\cal C}$ contains at most one of $\nu$
and the negation of $\nu$.
Assume that there exists a
clause in ${\cal C}$ containing some variable $\nu \in {\bf Var}$
and its negation. 
Then such a clause is satisfied
by every function $\phi \colon {\bf Var} \to \mathbb{S}$ 
and can be deleted without changing the number of solutions. 
That is, 
$\# {\rm SAT}({\bf Var},{\cal C}) = 
\# {\rm SAT}({\bf Var},{\cal C}^{\prime})$, 
where ${\cal C}^{\prime}$ is the set of clauses 
obtained from ${\cal C}$ by removing this clause. 
Furthermore, we assume that, 
for every variable $\nu \in {\bf Var}$, 
there exists a clause in ${\cal C}$ containing 
$\nu$ or the negation of $\nu$.  
If there exists a
variable $\nu \in {\bf Var}$ such that no clause 
in ${\cal C}$
contains $\nu$ or its negation, 
then 
removing $\nu$
divides the number of solutions by two. 
That is, 
$\# {\rm SAT}({\bf Var},{\cal C}) = 
2 \cdot \# {\rm SAT}({\bf Var} \setminus \{\nu\},{\cal C})$.
Thus, $\# {\rm SAT}({\bf Var},{\cal C}) > 2^{n-1}$
if and only if 
$\# {\rm SAT}({\bf Var} \setminus \{\nu\},{\cal C}) > 2^{n-2}$.

First, we prove the following lemma. 

\begin{lemma} \label{lem:majority-sat-to-zero-partitions} 
There exist an integer $N \in \mathbb{N}$ and a vector $w \in \mathbb{N}^N$ 
such that 
\begin{description}
\setlength{\parskip}{0mm} 
\setlength{\itemsep}{1.2mm} 
\item[(A1)]
$n + 1 \le N \le 14mn$, 
\item[(A2)]
$\log_2 w_i \le 36mn$ for every integer $i \in [N]$, and 
\item[(A3)] 
$Z(w) = 2 \cdot \# {\rm SAT}({\bf Var},{\cal C})$, where 
we define  
$Z(w) \coloneqq |\{\varepsilon \in \mathbb{S}^N \mid \langle w,\varepsilon \rangle = 0\}|$. 
\end{description}
Furthermore, we can compute 
$N, w$ in time bounded by a polynomial in $n,m$. 
\end{lemma} 

In what follows, we fix an integer $N \in \mathbb{N}$ and a vector $w \in \mathbb{N}^N$ 
satisfying (A1), (A2), and (A3) in Lemma~\ref{lem:majority-sat-to-zero-partitions}. 
Notice that (A3) of Lemma~\ref{lem:majority-sat-to-zero-partitions} implies that 
$\# {\rm SAT}({\bf Var},{\cal C}) > 2^{n-1}$ if and only if 
$Z(w) > 2^n$. 

Define $\ell$ as the smallest positive integer such that 
$2^{\ell} > w([N])$.
Define $\sigma \coloneqq N+\ell+3$ and $L \coloneqq 2^{\ell}$. 
Furthermore, we define the 
vector $\alpha \in \mathbb{N}^{\sigma}$ by 
\begin{equation*}
\alpha \coloneqq
(4w_1,4w_2,\dots,4w_N,2,4,\dots,L, 2L-2, 2L+1, 2L+1). 
\end{equation*}
Define 
\begin{equation*} 
{\cal A}(\alpha) \coloneqq 
\frac{1}{2}\sum_{\gamma \in \mathbb{S}^{\sigma}}
|\langle \alpha, \gamma \rangle|, \ \ \ 
C \coloneqq 
2^N
\Big(
12L^2 + 2 + 6\sum_{i \in [N]}(w_i)^2
\Big). 
\end{equation*}
Then we prove the following lemma relating 
$Z(w)$ to ${\cal A}(\alpha)$. 

\begin{lemma} \label{lem:absolute-sum-identity}
${\cal A}(\alpha)
= 
C - 2 Z(w)$. 
\end{lemma} 
Notice that since $C$ can be computed in time bounded by a polynomial in $n,m$, 
Lemma~\ref{lem:absolute-sum-identity} implies that 
if ${\cal A}(\alpha)$ can be computed in time bounded by a polynomial 
in $n,m$, then 
$Z(w)$ can be computed in time bounded by a polynomial 
in $n,m$. 

Define $H \coloneqq 2^{\sigma}(\alpha([\sigma]))^2$.
In order to introduce the next lemma, we  
calculate the integers 
$d_i,M_i,\kappa_i$ for each integer $i \in [\sigma]$ by using 
Algorithm~\ref{alg:construct-rotation-parameters}. 

\begin{algorithm}[ht]
Define $d_1 \coloneqq 1$, $M_1 \coloneqq 2H$, and $\kappa_1 \coloneqq \alpha_1$.\\ 
\For{$i = 2,3,\dots,\sigma$}
{
Define $d_i \coloneqq M_{i-1} + d_{i-1}$, $M_i \coloneqq 2Hd_i + M_{i-1}$, 
and $\kappa_i \coloneqq \alpha_i d_i + \kappa_{i-1}$.
}
\caption{Algorithm for defining $M_i,d_i,\kappa_i$ for each integer $i \in [\sigma]$}
\label{alg:construct-rotation-parameters}
\end{algorithm}

It is not difficult to see that 
$d_i,M_i,\kappa_i \in \mathbb{N}$ for every
integer $i \in [\sigma]$. 
Then we define 
$d \coloneqq d_{\sigma}$,
$M \coloneqq M_{\sigma}$, 
$\kappa \coloneqq \kappa_{\sigma}$, 
and $Q \coloneqq M / 2^{\sigma}$. 
Since $M_{\sigma}$ is divisible by $2H$, $Q \in \mathbb{N}$. 

For every integer $i \in [\sigma-1]$, 
if $\kappa_i < M_i/2$, then 
\begin{equation*}
\kappa_{i+1} = \alpha_{i+1} d_{i+1} + \kappa_i <  
Hd_{i+1} + (M_i/2) = M_{i+1} /2. 
\end{equation*}
Thus, since $\kappa_1 = \alpha_1 < H = M_1/2$, 
we have $\kappa_i < M_i/2$ for every integer $i \in [\sigma]$.

As proved in the proof of Lemma~\ref{lem:height-sum-approximation}, 
$M \le 2^{\sigma}(H+1)^{\sigma}$. Thus, 
\begin{equation*}
\log_2 M \le 
\sigma \log_2 (4H) = \sigma(\sigma + 2\log_2 \alpha([\sigma]) + 2).
\end{equation*}
Since $\alpha([\sigma]) = 4 \cdot w([N]) + 8L - 2$ and 
$w([N]) < L$, we have $\alpha([\sigma]) < 12L = 12\cdot 2^{\ell}$. 
Thus, we have $\log_2 \alpha([\sigma]) < \ell + 4$. 
This implies that  
$\log_2 M < \sigma(\sigma + 2\ell + 10)$ holds.
Furthermore, 
since $w([N]) \le N2^{36mn}$ and $2^{\ell -1} \le w([N])$, we have
\begin{equation*} 
\ell \le 36mn + \log_2 (14mn) + 1.
\end{equation*} 
Thus, since $\sigma = N + \ell + 3$, 
\begin{equation*}
\sigma \le 50mn + \log_2 (14mn) + 4. 
\end{equation*}
These imply that 
the encoding length of $M$ is $O(m^2n^2)$. 
Since $d, \kappa \le M$, 
the encoding lengths of $d, \kappa$ are $O(m^2n^2)$. 

For each integer $i \in \mathbb{Z}$, 
we define 
$\xi(i) \coloneqq id \bmod M$. 
Furthermore, we define the function $\beta \colon \mathbb{Z}_+ \to \mathbb{R}$
as follows. 
Define $\beta(0) \coloneqq - \alpha([\sigma]) / 2$. 
For each integer $i \in \mathbb{Z}_+$, we define $\beta(i+1)$ 
in such a way that 
\begin{equation*}
\beta(i+1) - \beta(i) = 
\begin{cases}
1 & \mbox{if $0 \le \xi(i) < \kappa$}\\
-1 & \mbox{if $M/2 \le \xi(i) < (M/2) + \kappa$}\\
0 & \mbox{otherwise}. 
\end{cases}
\end{equation*}
Notice that since $\kappa < M/2$, 
$\beta$ is well-defined. 
Furthermore, we define $T \coloneqq \sum_{i=0}^{M-1}|\beta(i)|$. 

\begin{lemma} \label{lem:height-sum-approximation}
$|(T/Q) - {\cal A}(\alpha)| < 1$. 
\end{lemma} 

\begin{figure}[ht]
\centering
\includegraphics[width = 15cm]{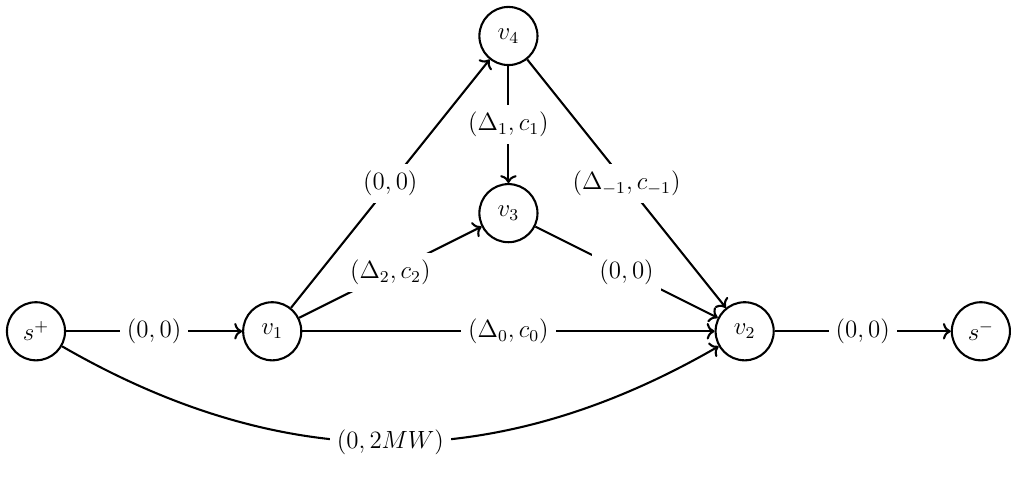}
\caption{The fixed graph used in the reduction.}
\label{fig:fixed-dynamic-network}
\end{figure}

Finally, we construct the instance of the bounded-cost 
dynamic flow problem to which we reduce 
the given instance of {\sc MajoritySat}. 
Define $W \coloneqq (M/2) + 2M^2$, 
\begin{gather*}
\Delta_{-1} \coloneqq M - d, \ 
\Delta_0 \coloneqq 0, \
\Delta_1 \coloneqq M + d, \
\Delta_2 \coloneqq M \\ 
\omega_{-1} \coloneqq 1, \ 
\omega_0 \coloneqq 0, \
\omega_1 \coloneqq 1, \
\omega_2 \coloneqq 0.  
\end{gather*}
We define the parameters of the instance of 
the bounded-cost 
dynamic flow problem 
as 
follows. 
We define 
$F \coloneqq W + \kappa$, 
$\Theta \coloneqq F - 1$, and 
$B \coloneqq \Gamma + Q(C - 2^{n+1} - 1)$,
where we define 
$\Gamma \coloneqq MW(2F - W)$. 
The topology of the reduced 
directed graph $D = (V,A)$ is defined as 
in Figure~\ref{fig:fixed-dynamic-network}. 
For each integer $i \in \{-1,0,1,2\}$, we define 
$c_i \coloneqq M(F - \Delta_i) + \omega_i$. 
For each arc $a \in A$, 
the pair of numbers attached to $a$ in Figure~\ref{fig:fixed-dynamic-network}
shows $(\tau(a), {\bf cost}(a))$. 
Finally, for each arc $a \in A$, 
we define ${\bf cap}(a) \coloneqq 1$. 

\begin{lemma} \label{lem:exact-dynamic-flow-cost}
$\Gamma + T = \min\{{\bf Cost}(f) \mid f \in {\cal F}\}$. 
\end{lemma} 

We are now ready to prove Theorem~\ref{thm:fixed-graph-pp-hardness}. 

\begin{proof}[Proof of Theorem~\ref{thm:fixed-graph-pp-hardness}]
In what follows, we prove that 
$\# {\rm SAT}({\bf Var},{\cal C}) > 2^{n-1}$
if and only if 
there exists an element $f \in {\cal F}$ 
such that 
${\bf Cost}(f) \le B$. 

Assume that 
$\# {\rm SAT}({\bf Var},{\cal C}) > 2^{n-1}$.
Then Lemma~\ref{lem:majority-sat-to-zero-partitions} implies that 
$Z(w) > 2^n$.
Since $Z(w)$ is an integer, $Z(w) \ge 2^n +1$. 
This and Lemma~\ref{lem:absolute-sum-identity} imply that 
${\cal A}(\alpha) \le C - 2^{n+1} - 2$.  
Since 
Lemma~\ref{lem:height-sum-approximation}
implies that 
$T/Q < {\cal A}(\alpha) + 1$, we have 
\begin{equation*}
\Gamma + T < \Gamma + Q({\cal A}(\alpha) + 1)
\le \Gamma + Q(C - 2^{n+1} - 1) = B.  
\end{equation*}
Thus, Lemma~\ref{lem:exact-dynamic-flow-cost}
implies that 
there exists an element $f \in {\cal F}$ 
such that 
${\bf Cost}(f) \le B$.

Assume that 
there exists an element $f \in {\cal F}$ 
such that 
${\bf Cost}(f) \le B$.
In order to prove this direction by contradiction, 
we assume that 
$\# {\rm SAT}({\bf Var},{\cal C}) \le 2^{n-1}$.
Then Lemma~\ref{lem:majority-sat-to-zero-partitions} implies that 
$Z(w) \le 2^n$.
Thus, Lemma~\ref{lem:absolute-sum-identity} implies that 
${\cal A}(\alpha) \ge C - 2^{n+1}$.  
Since 
Lemma~\ref{lem:height-sum-approximation}
implies that 
${\cal A}(\alpha) - 1 < T/Q$, we have 
\begin{equation*}
\Gamma + T > \Gamma + Q({\cal A}(\alpha) - 1)
\ge \Gamma + Q(C - 2^{n+1} - 1) = B.  
\end{equation*}
However, Lemma~\ref{lem:exact-dynamic-flow-cost}
implies that 
there does not exist an element $f \in {\cal F}$ 
such that 
${\bf Cost}(f) \le B$.
This is a contradiction.
This completes the proof. 
\end{proof} 

In the reduced dynamic network, ${\bf cap}(a) = 1$ 
holds
for every arc $a \in A$.
Thus, $F$ is equal to 
$\max_{f \in \mathcal{F}}\partial f(s^+,F-1)$, 
and 
$F - 1$ is the minimum integer $\theta \in \mathbb{Z}_+$ 
such that $\mathcal{F} \neq \emptyset$ when 
we replace $\Theta$ with $\theta$. 
That is, the hardness result holds even if 
we focus on maximum dynamic flows 
and quickest dynamic flows. 
If parallel arcs are permitted, then 
we may identify
$v_4$ (resp.\ $v_3$) with $v_1$ (resp.\ $v_2$). 
The arcs $(v_1,v_2)$, $(v_1,v_3)$, $(v_4,v_2)$, and $(v_4,v_3)$
become parallel arcs, and the arcs $(v_1,v_4)$ and 
$(v_3,v_2)$ can 
be removed. The same proof can be applied to the resulting graph.
That is, the hardness result holds for 
a directed multigraph with four vertices.

\section{Proof of Lemma~\ref{lem:majority-sat-to-zero-partitions}}

There exists 
a Boolean circuit consisting of 
$n$ input gates, 
single-input NOT gates ($\neg$),  
two-input AND gates ($\wedge$), and 
two-input OR gates ($\vee$)
such that, 
for every function $\phi \colon {\bf Var} \to \mathbb{S}$, 
the circuit outputs True on the input corresponding to
$\phi$ 
if and only if 
$\phi$ is a solution to the instance 
$({\bf Var}, {\cal C})$.\footnote{%
The value $1$ corresponds to True, and 
the value $-1$ corresponds to False.} 
Furthermore, we can construct such a Boolean circuit 
in time bounded by a polynomial in $n,m$. 
In order to avoid trivial cases, we assume that 
its output gate is an AND gate or an OR gate.
(If the output gate $g$ is an input gate or a NOT gate, then 
we add $g \vee g$.)    
It is not difficult to see that the total number of 
NOT gates, AND gates, and OR gates of this circuit 
is at most $2mn$. 
Since these gates can be implemented by using 
at most three two-input NAND gates, we can represent the instance 
$({\bf Var}, {\cal C})$ as 
a Boolean circuit ${\bf B}$ consisting of
$n$ input gates and  
at most $6mn$ two-input NAND gates.
(Recall that a two-input NAND gate for variables $x_i,x_j$ is 
$\neg (x_i \wedge x_j)$.)  
In what follows, we define $\Lambda$ as the total number of NAND gates 
of ${\bf B}$. 
Define $\Lambda_+ \coloneqq \Lambda + n$, which 
is the number of gates in 
${\bf B}$.

We order the $\Lambda_+$ gates in ${\bf B}$ as follows. 
\begin{itemize}
\setlength{\parskip}{0mm} 
\setlength{\itemsep}{1.2mm} 
\item
The first $\Lambda$ gates are NAND gates, and the remaining 
gates are input gates.  
In addition, the $\Lambda$th gate is the output gate of ${\bf B}$. 
\item
For each pair of NAND gates $g_i,g_j$ in ${\bf B}$, 
if $g_j$ is reachable from $g_i$ in ${\bf B}$, then 
$g_i$ precedes $g_j$ in this ordering. 
\end{itemize}

We introduce a 
variable vector $x \in \mathbb{S}^{2\Lambda + n}$. 
For each integer $i \in [\Lambda]$, $x_i$ represents 
the output of the $i$th gate, which is a NAND gate. 
For each integer $i \in [\Lambda_+] \setminus [\Lambda]$, $x_i$ represents 
the input value of the $i$th gate, which is an input gate. 
Finally, for each integer $i \in [2\Lambda + n] \setminus [\Lambda_+]$, 
$x_i$ is an auxiliary variable for the $(i - \Lambda_+)$th gate. 

For each pair $(i,j) \in [\Lambda] \times [2\Lambda + n]$, 
we define the integer $c_{i,j} \in \mathbb{Z}_+$ as follows. 
\begin{itemize}
\setlength{\parskip}{0mm} 
\setlength{\itemsep}{1.2mm} 
\item
If (i) $j - i = \Lambda_+$, or (ii) $j \le \Lambda_+$ and exactly one 
wire is connected from the $j$th gate to the $i$th gate, then 
we define $c_{i,j} \coloneqq 1$. 
\item
If (i) $i = j$, or (ii) $j \le \Lambda_+$ and 
two wires are connected from the $j$th gate to the $i$th gate, then 
we define $c_{i,j} \coloneqq 2$.
\item
Otherwise, 
we define $c_{i,j} \coloneqq 0$.
\end{itemize}
Then we consider the following system of 
equations. 
\begin{equation} \label{eq:nand-constraint-system}
x_{\Lambda} = 1, \ \ \ \ \ 
\forall i \in [\Lambda] \colon 
\sum_{j \in [2\Lambda + n]}c_{i,j}x_j = 1.
\end{equation}
Notice that $x_{\Lambda} = 1$ guarantees that 
the restriction of $x$ to $[\Lambda_+] \setminus [\Lambda]$
corresponds to a solution to the instance $({\bf Var}, {\cal C})$. 
In what follows, for each integer $i \in [\Lambda_+] \setminus [\Lambda]$, 
we define $\nu_i$ as the variable in ${\bf Var}$ corresponding to 
the $i$th gate. 

\begin{lemma} \label{lem:nand-gate-encoding}
Consider the following equation 
for variables $y_1,y_2,y_3,y_4 \in \mathbb{S}$. 
\begin{equation} \label{eq:nand-gate-equation}
y_1 + y_2 + 2y_3 + y_4 = 1.
\end{equation}
If $y_1,y_2$ are fixed, then $y_3,y_4$ are uniquely 
determined. 
In addition, 
$y_3$ is the output obtained by applying 
a two-input {\rm NAND} gate 
to $y_1,y_2$. 
\end{lemma}
\begin{proof}
This lemma follows by checking the four possible input pairs.
\end{proof}

\begin{lemma} \label{lem:unique-gate-extension} 
Assume that we are given solutions 
$x^{\prime},x^{\prime\prime}$ 
to \eqref{eq:nand-constraint-system}. 
If $x^{\prime}_i = x^{\prime\prime}_i$ holds
for every integer $i \in [\Lambda_+] \setminus [\Lambda]$, then 
$x^{\prime} = x^{\prime\prime}$. 
\end{lemma} 
\begin{proof}
Assume that 
$x^{\prime}_i = x^{\prime\prime}_i$ holds
for every integer $i \in [\Lambda_+] \setminus [\Lambda]$. 

Let $i_1,i_2$ be the integers in $[\Lambda_+]$ such that 
wires are connected from the $i_1$th gate and the $i_2$th gate to 
the first gate. Notice that $i_1 = i_2$ may hold. 
Then the constraint in \eqref{eq:nand-constraint-system} for the 
first gate can be described as follows. 
\begin{equation*}
x_{i_1} + x_{i_2} + 2 x_1 + x_{\Lambda_+ + 1} = 1. 
\end{equation*}
Since
$x^{\prime}_{i_1} = x^{\prime\prime}_{i_1}$ and 
$x^{\prime}_{i_2} = x^{\prime\prime}_{i_2}$, 
Lemma~\ref{lem:nand-gate-encoding}
implies that 
$x^{\prime}_1 = x^{\prime\prime}_1$
and 
$x^{\prime}_{\Lambda_+ + 1} = x^{\prime\prime}_{\Lambda_+ + 1}$. 

Let $k$ be an integer in $[\Lambda] \setminus \{1\}$.
Assume that  
$x^{\prime}_i = x^{\prime\prime}_i$ for every integer $i \in [k-1]$. 
Then the wires connected to the $k$th gate 
come from the $i$th gate 
such that $i \in [k-1] \cup ([\Lambda_+] \setminus [\Lambda])$. 
Thus, Lemma~\ref{lem:nand-gate-encoding}
implies that 
$x^{\prime}_k = x^{\prime\prime}_k$
and 
$x^{\prime}_{\Lambda_+ + k} = x^{\prime\prime}_{\Lambda_+ + k}$. 
This completes the proof. 
\end{proof} 

Notice that the contraposition of Lemma~\ref{lem:unique-gate-extension}
implies that, for every pair of distinct solutions 
$x^{\prime}$, $x^{\prime\prime}$ to \eqref{eq:nand-constraint-system}, 
the restrictions of $x^{\prime}$, $x^{\prime\prime}$ to 
$[\Lambda_+] \setminus [\Lambda]$ are different vectors. 

\begin{lemma} \label{lem:sat-gate-assignments} 
Assume that we are given a solution $x$ to \eqref{eq:nand-constraint-system}. 
Define the function $\phi_x \colon {\bf Var} \to \mathbb{S}$ by 
$\phi_x(\nu_i) \coloneq x_i$ for each element $\nu_i \in {\bf Var}$.
Then $\phi_x$ is a solution to the instance $({\bf Var},{\cal C})$. 

Conversely, 
we assume that 
there exists a solution $\phi$ 
to the instance $({\bf Var},{\cal C})$. 
Then there exists a solution $x^{\phi}$ 
to \eqref{eq:nand-constraint-system} such that 
$x^{\phi}_i = \phi(\nu_i)$
for every integer $i \in [\Lambda_+] \setminus [\Lambda]$.
\end{lemma} 
\begin{proof}
This lemma immediately follows from the second statement of 
Lemma~\ref{lem:nand-gate-encoding}. 
\end{proof} 

\begin{lemma} \label{lem:gate-solution-count} 
The number of
solutions to \eqref{eq:nand-constraint-system} 
is equal to $\# {\rm SAT}({\bf Var},{\cal C})$. 
\end{lemma}
\begin{proof}
This lemma follows from
Lemmas~\ref{lem:unique-gate-extension} and  
\ref{lem:sat-gate-assignments}.
\end{proof} 

Define the vector $b \in \mathbb{Z}_+^{2\Lambda+n}$ by
\begin{equation*}
b_j \coloneqq 
\displaystyle{4^{\Lambda} \cdot {\bf 1}_{\{j = \Lambda\}} + \sum_{i \in [\Lambda]}4^{i-1} c_{i,j}}. 
\end{equation*}
Recall that 
we assume that, 
for every variable $\nu \in {\bf Var}$, 
there exists a clause containing 
$\nu$ or the negation of $\nu$. 
Thus, $b_j > 0$ for every integer $j \in [2\Lambda+n]$.
Furthermore, we define 
\begin{equation*}
N \coloneq 2\Lambda + n + 1, \ \ \ 
b^{\ast} \coloneqq \sum_{i \in [\Lambda+1]}4^{i-1}, \ \ \ 
w \coloneqq (b_1,b_2,\dots,b_{2\Lambda+n},b^{\ast}). 
\end{equation*}
Notice that $N \le 2 \cdot 6mn + n + 1 \le 14mn$.
Furthermore, for every integer $i \in [N]$, 
\begin{equation*}
\log_2 w_i 
\le \log_2\big( \sum_{i \in [\Lambda + 1]}4^i \big)
\le \log_2\big( 4^{3\Lambda} )
\le 6 \Lambda \le 36mn. 
\end{equation*}

\begin{lemma} \label{lem:base-four-equivalence}
For each vector $x \in \mathbb{S}^{2\Lambda + n}$, 
$x$ is a solution to \eqref{eq:nand-constraint-system} if and only if 
$\langle b,x \rangle = b^{\ast}$. 
\end{lemma}
\begin{proof}
Let $x$ be a vector in $\mathbb{S}^{2\Lambda + n}$. 
Then
\begin{equation} \label{eq:base-four-expansion}
\begin{split}
\langle b,x \rangle - b^{\ast} 
& = \sum_{j \in [2\Lambda + n]} b_jx_j - \sum_{i \in [\Lambda+1]}4^{i-1} \\
& = 4^{\Lambda}x_{\Lambda} + \sum_{i \in [\Lambda]}\sum_{j \in [2\Lambda + n]}
4^{i-1}c_{i,j}x_j 
- \sum_{i \in [\Lambda+1]}4^{i-1} \\
& = 4^{\Lambda}(x_{\Lambda} - 1) + \sum_{i \in [\Lambda]}4^{i-1}\Big(\sum_{j \in 
[2\Lambda + n]}c_{i,j}x_j 
- 1\Big).
\end{split} 
\end{equation}
This implies that 
if $x$ is a solution to \eqref{eq:nand-constraint-system}, then 
$\langle b,x \rangle - b^{\ast} = 0$. 

Assume that $\langle b,x \rangle = b^{\ast}$. 
For each integer $i \in [\Lambda]$, we define 
\begin{equation} \label{eq:gate-residual-definition}
{\sf res}(i) \coloneqq
\frac{1}{2}
\Big(\sum_{j \in [2\Lambda + n]}c_{i,j}x_j - 1\Big).
\end{equation}
Furthermore, we define 
${\sf res}(0) \coloneqq (x_{\Lambda} - 1)/2$. 
Since the first term of the right-hand side of 
\eqref{eq:gate-residual-definition} is in the form of 
the left-hand side of \eqref{eq:nand-gate-equation}, 
$-3 \le {\sf res}(i) \le 2$ and 
${\sf res}(i)$ is an integer for every integer $i \in [\Lambda]$.
Clearly, these statements hold for ${\sf res}(0)$. 

Since $\langle b,x \rangle = b^{\ast}$, 
\eqref{eq:base-four-expansion} implies that 
\begin{equation} \label{eq:base-four-residual-identity}
0 = 
\frac{\langle b,x \rangle - b^{\ast}}{2}
= 
4^{\Lambda}\cdot {\sf res}(0) + 
\sum_{i \in [\Lambda]}4^{i-1}\cdot {\sf res}(i). 
\end{equation}
Since $-3 \le {\sf res}(1) \le 2$, 
we have ${\sf res}(1) = 0$. 
Similarly, by dividing \eqref{eq:base-four-residual-identity} by four several times, 
we can prove that 
${\sf res}(i) = 0$ for every integer $i \in [\Lambda] \setminus \{1\}$. 
Finally, since 
we obtain $4^{\Lambda} \cdot {\sf res}(0) = 0$, 
we have ${\sf res}(0) = 0$.
This completes the proof. 
\end{proof} 
The following lemma completes the proof of Lemma~\ref{lem:majority-sat-to-zero-partitions}.

\begin{lemma} \label{lem:zero-partition-count}
$Z(w) = 2 \cdot \# {\rm SAT}({\bf Var},{\cal C})$. 
\end{lemma} 
\begin{proof}
For each vector $x \in \mathbb{S}^{2\Lambda + n}$
such that $\langle b,x \rangle = b^{\ast}$, 
if we define the vector $\varepsilon \in \mathbb{S}^N$ by 
$\varepsilon_i \coloneqq x_i$ for each integer $i \in [N-1]$ and 
$\varepsilon_N \coloneqq -1$, then $\langle w,\varepsilon \rangle = 0$. 
Conversely, for each vector $\varepsilon \in \mathbb{S}^N$
such that $\varepsilon_N = -1$ and $\langle w,\varepsilon \rangle = 0$,
if we define the vector $x \in \mathbb{S}^{2\Lambda + n}$ by 
$x_i \coloneqq \varepsilon_i$ for each integer $i \in [N-1]$, 
then $\langle b,x \rangle = b^{\ast}$.
Thus, 
\begin{equation*}
|\{x \in \mathbb{S}^{2\Lambda + n} \mid \langle b,x \rangle = b^{\ast}\}|
= 
|\{\varepsilon \in \mathbb{S}^N \mid 
\langle w,\varepsilon \rangle = 0, \ 
\varepsilon_N = -1\}|.
\end{equation*}
Furthermore, 
since 
$\langle w, -\varepsilon \rangle = 0$
for every vector $\varepsilon \in \mathbb{S}^N$
such that $\langle w,\varepsilon \rangle = 0$, 
\begin{equation*}
|\{\varepsilon \in \mathbb{S}^N \mid 
\langle w,\varepsilon \rangle = 0, \ 
\varepsilon_N = 1\}|
= 
|\{\varepsilon \in \mathbb{S}^N \mid 
\langle w,\varepsilon \rangle = 0, \ 
\varepsilon_N = -1\}|.
\end{equation*}
Thus, since 
\begin{equation*}
Z(w) = 
|\{\varepsilon \in \mathbb{S}^N \mid 
\langle w,\varepsilon \rangle = 0, \ 
\varepsilon_N = 1\}|
+ 
|\{\varepsilon \in \mathbb{S}^N \mid 
\langle w,\varepsilon \rangle = 0, \ 
\varepsilon_N = -1\}|, 
\end{equation*}
Lemmas~\ref{lem:gate-solution-count} 
and \ref{lem:base-four-equivalence} imply that
$Z(w) = 2 \cdot \# {\rm SAT}({\bf Var},{\cal C})$.
This completes the proof. 
\end{proof} 

\section{Proof of Lemma~\ref{lem:absolute-sum-identity}}

In this section, we use the notation $\{ \cdot \}_{\rm mult}$ 
to represent a multiset. 

Define the vector $\widehat{\alpha} \in \mathbb{N}^{\ell}$ by 
$\widehat{\alpha} \coloneqq (2,4,\dots,L)$. 
Define the multiset $U$ by 
\begin{equation*}
U \coloneqq \{(\langle \gamma, \widehat{\alpha}\rangle + \gamma^{\prime} (2L-2))/4 
\mid \gamma \in \mathbb{S}^{\ell}, \gamma^{\prime} \in \mathbb{S}\}_{\rm mult}.
\end{equation*}

\begin{lemma} \label{lem:middle-multiset}
$U = \{-(L-1),-(L-2),\dots,-1,0,0,1,2,\dots,L-1\}_{\rm mult}$. 
\end{lemma} 
\begin{proof}
For each vector $\gamma \in \mathbb{S}^{\ell}$, 
we define ${\bf ns}(\gamma)$ by 
\begin{equation*}
{\bf ns}(\gamma) \coloneqq \sum_{i \in [\ell] \colon \gamma_i = -1}
\widehat{\alpha}_i.
\end{equation*}
Then 
\begin{equation*}
\{{\bf ns}(\gamma) / 2 \mid \gamma \in \mathbb{S}^{\ell}\} = 
\{0,1,\dots,L-1\}.
\end{equation*}
For every vector $\gamma \in \mathbb{S}^{\ell}$ and 
every integer $\gamma^{\prime} \in \mathbb{S}$,  
\begin{equation*}
\frac{\langle \gamma, \widehat{\alpha} \rangle + \gamma^{\prime} (2L -2)}{4}
=
\begin{cases}
(L-1) - ({\bf ns}(\gamma)/2) & \mbox{if $\gamma^{\prime} = 1$}\\
- ({\bf ns}(\gamma)/2) & \mbox{otherwise}. 
\end{cases}
\end{equation*}
This completes the proof.
\end{proof}

Define the functions 
${\cal O} \colon \mathbb{Z} \times U \to \mathbb{Z}$ 
and 
${\cal O}^{\ast} \colon \mathbb{Z} \to \mathbb{Z}$ 
by
\begin{equation*}
{\cal O}(z,u) 
\coloneqq 
|2(z + u) + (2L + 1)| 
+ 
|2(z + u) - (2L + 1)|, \ \ \ \ 
{\cal O}^{\ast}(z) 
\coloneqq 
\sum_{u \in U}
{\cal O}(z,u). 
\end{equation*}
Define the function 
${\cal P} \colon \mathbb{Z} \to \mathbb{Z}$ by 
\begin{equation*}
{\cal P}(z) 
\coloneqq 
{\cal O}^{\ast}(z)
+ 
\sum_{u \in U}
4|z + u|. 
\end{equation*}
Then it is not difficult to see that 
\begin{equation} \label{eq:absolute-sum-as-P}
{\cal A}(\alpha)
=
\sum_{\varepsilon \in \mathbb{S}^N}
{\cal P}(\langle w, \varepsilon \rangle). 
\end{equation}

\begin{lemma} \label{lem:outer-sum-increments}
For every integer $z \in [L-1]$, 
${\cal O}^{\ast}(z + 1) - {\cal O}^{\ast}(z) = 4z - 2$.
In addition, we have 
${\cal O}^{\ast}(1) - {\cal O}^{\ast}(0) = 0$. 
\end{lemma} 
\begin{proof}
In order to prove this lemma, we need the following claims.

\begin{claim} \label{clm:outer-summand-maximum}
For every integer $z \in \mathbb{Z}$ and 
every element $u \in U$,
\begin{equation*} 
{\cal O}(z,u) =
\max\{4|z + u|, 4L+2\}.
\end{equation*}
\end{claim}
\begin{proof}
Assume that 
$-(2L+1) \le 2(z+u) \le 2L+1$. 
Then 
\begin{equation*}
{\cal O}(z,u) = (2(z+u) + 2L+1) + (2L+1 - 2(z+u))
= 4L+2. 
\end{equation*}
Assume that 
$2L+1 < 2(z+u)$. 
Then 
\begin{equation*}
{\cal O}(z,u) = (2(z+u) + 2L+1) + (2(z+u) - (2L+1))
= 4(z+u) = 4|z+u|. 
\end{equation*}
Assume that 
$2(z+u) < -(2L+1)$. 
Then 
\begin{equation*}
{\cal O}(z,u) = (-2(z+u) - (2L+1)) + (- 2(z+u) + 2L+1)
= -4(z+u) = 4|z+u|. 
\end{equation*}
This completes the proof. 
\end{proof}

\begin{claim} \label{clm:outer-summand-increments}
For every integer $z \in [L-1]_0$ and every element $u \in U$, 
\begin{equation*}
{\cal O}(z + 1,u) - {\cal O}(z,u) =
2 \cdot {\bf 1}_{\{z + u = L\}} 
+ 
4 \cdot {\bf 1}_{\{z + u > L\}}. 
\end{equation*}
\end{claim}
\begin{proof}
Assume that $z + u \le L-1$.
Then since $z + u \ge - (L-1)$, 
$|z + u| \le L -1$. 
Thus, we have $|z+u+1| \le L$. 
This and Claim~\ref{clm:outer-summand-maximum} imply that 
\begin{equation*}
{\cal O}(z+1,u) - {\cal O}(z,u)
= (4L + 2) - (4L + 2) = 0.  
\end{equation*}
Assume that $z + u = L$. 
Then $|z+u+1| = L + 1$. Thus, 
Claim~\ref{clm:outer-summand-maximum} implies that 
\begin{equation*}
{\cal O}(z+1,u) - {\cal O}(z,u)
= (4L + 4) - (4L + 2) = 2.  
\end{equation*}
Assume that $z + u \ge L+1$. 
Then $z+u+1 \ge L + 1$. Thus, 
Claim~\ref{clm:outer-summand-maximum} implies that 
\begin{equation*}
{\cal O}(z+1,u) - {\cal O}(z,u)
= 4(z+u+1) - 4(z+u) = 4.  
\end{equation*}
This completes the proof. 
\end{proof} 

Let $z$ be an integer in $[L-1]$. 
Since $1 \le z < L$, 
there exists exactly one occurrence $u \in U$ 
such that 
$z + u = L$. 
For each element $u \in U$, 
if $L - z + 1 \le u$, then 
$z + u > L$.
This implies that the number of elements $u \in U$ such that 
$z + u > L$ is $z - 1$. 
Thus, Claim~\ref{clm:outer-summand-increments} implies that
\begin{equation*}
{\cal O}^{\ast}(z+1)
-  
{\cal O}^{\ast}(z) 
=  
2 + 4(z-1) = 4z -2.
\end{equation*}
In addition, since $u < L$ for every element $u \in U$, 
Claim~\ref{clm:outer-summand-increments} implies that  
${\cal O}^{\ast}(1)
-  
{\cal O}^{\ast}(0) 
= 0$.
\end{proof}

\begin{lemma} \label{lem:P-closed-form}
For every integer $z \in \mathbb{Z}$ such that 
$|z| \le L$,
\begin{equation*}
{\cal P}(z) = 
12L^2 + 6z^2 + 2(1 - {\bf 1}_{\{z = 0\}}). 
\end{equation*}
\end{lemma} 
\begin{proof}
First, we consider the case where $z = 0$. 
Since 
\begin{equation*}
\sum_{u \in U}4|u| = 4L(L-1), \ \ \ 
\sum_{u \in U}|2u + (2L + 1)| = 
\sum_{u \in U}|2u - (2L + 1)| = 
2L(2L+1), 
\end{equation*}
we have 
$\mathcal{P}(0) = 
4L(2L+1) + 4L(L-1)
= 12L^2$. 

In what follows, we consider 
an integer $z \in \mathbb{Z}$ such that 
$1 \le |z| \le L$. 
Since $U = \{-u \mid u \in U\}_{\rm mult}$, 
we have 
$\mathcal{P}(z) = \mathcal{P}(-z)$ for every 
integer $z \in \mathbb{Z}$. 
Thus, it is sufficient to prove that, for 
every integer $z \in [L]$, 
we have ${\cal P}(z) = 12L^2 + 2 + 6z^2$. 

For every element $u \in U$, 
$z + u + 1 > 0$ if and only if 
$u \ge - z$. 
Thus, 
since $U$ contains two zeros, 
for every 
integer $z \in [L-1]$, 
\begin{equation} \label{eq:absolute-value-increments}
\sum_{u \in U}
(|z + u + 1| - |z + u|) = 
(L - (-z) + 1) - (2L - (L - (-z) +1)) =
2z + 2. 
\end{equation}
Lemma~\ref{lem:outer-sum-increments} and 
\eqref{eq:absolute-value-increments} imply that 
${\cal P}(z + 1) - {\cal P}(z) = 12z + 6$
for every integer $z \in [L-1]$. 
Thus, 
\begin{equation*}
\forall z \in [L] \colon 
{\cal P}(z) - {\cal P}(1) = 
\sum_{i=1}^{z-1}(12i + 6) = 6z^2 - 6. 
\end{equation*}
Thus, since 
${\cal P}(1) = 12L^2 + 8$, 
${\cal P}(z) = 12L^2 + 6z^2 + 2$ 
holds for every integer $z \in [L]$. 
\end{proof}

Lemma~\ref{lem:P-closed-form} and 
\eqref{eq:absolute-sum-as-P} imply that 
\begin{equation} \label{eq:absolute-sum-counting-identity}
{\cal A}(\alpha) = 
2^N(12L^2 + 2) + 6 \sum_{\varepsilon \in \mathbb{S}^N}
\langle w,\varepsilon \rangle^2
- 2 Z(w). 
\end{equation}
Notice that 
\begin{equation*}
\sum_{\varepsilon \in \mathbb{S}^N}
\langle w,\varepsilon \rangle^2
= 
\sum_{\varepsilon \in \mathbb{S}^N}
\big(\sum_{i \in [N]}
\varepsilon_iw_i
\big)^2
= 
2^N\sum_{i \in [N]}
(w_i)^2
+
\sum_{\varepsilon \in \mathbb{S}^N}
\sum_{(i,j) \in [N]^2 \colon i \neq j}
\varepsilon_i\varepsilon_jw_iw_j. 
\end{equation*}
For each element $(i,j) \in [N]^2$ such that 
$i \neq j$, 
\begin{equation*}
\begin{split}
\sum_{\varepsilon \in \mathbb{S}^N}
\varepsilon_i\varepsilon_jw_iw_j
& = 
\sum_{\varepsilon \in \mathbb{S}^N \colon \varepsilon_i = 1}
\varepsilon_jw_iw_j
-
\sum_{\varepsilon \in \mathbb{S}^N \colon \varepsilon_i = -1}
\varepsilon_jw_iw_j\\
& = 
\sum_{\varepsilon \in \mathbb{S}^{[N] \setminus \{i\}}}
\varepsilon_jw_iw_j
- 
\sum_{\varepsilon \in \mathbb{S}^{[N] \setminus \{i\}}}
\varepsilon_jw_iw_j = 0.
\end{split}
\end{equation*}
Thus,
\eqref{eq:absolute-sum-counting-identity} completes the proof of Lemma~\ref{lem:absolute-sum-identity}. 

\section{Proof of Lemma~\ref{lem:height-sum-approximation}}

The following two lemmas
are used to prove Lemma~\ref{lem:height-sum-approximation}.

\begin{lemma} \label{lem:height-uniform-bound} 
For every integer $i \in [M-1]_0$, 
we have $|\beta(i)| \le \alpha([\sigma]) / 2$. 
\end{lemma}

\begin{lemma} \label{lem:balanced-height-subset} 
There exists a subset $I \subseteq [M-1]_0$ satisfying the following conditions. 
\begin{itemize}
\setlength{\parskip}{0mm} 
\setlength{\itemsep}{1.2mm} 
\item
$|I| = 2^\sigma \cdot \prod_{j=1}^{\sigma}(H - \alpha_j)$. 
\item
$I$ can be partitioned into 
$\{I_\gamma \mid \gamma \in \mathbb{S}^{\sigma}\}$
satisfying the following conditions. 
\begin{itemize}
\setlength{\parskip}{0mm} 
\setlength{\itemsep}{1.2mm} 
\item
For every vector $\gamma \in \mathbb{S}^{\sigma}$, 
$|I_{\gamma}| = \prod_{j=1}^{\sigma}(H - \alpha_j)$. 
\item
For every vector $\gamma \in \mathbb{S}^{\sigma}$ and 
every integer $i \in I_{\gamma}$, 
$\langle \alpha, \gamma \rangle/2 = \beta(i)$.
\end{itemize}
\end{itemize}
\end{lemma}

By using Lemmas~\ref{lem:height-uniform-bound} and 
\ref{lem:balanced-height-subset}, we can prove 
Lemma~\ref{lem:height-sum-approximation} as follows. 

\begin{proof}[Proof of Lemma~\ref{lem:height-sum-approximation}]
For every integer $i \in [\sigma-1]$, 
since $2Hd_i \le M_i$, 
\begin{equation*}
M_{i+1} = 2Hd_{i+1} + M_i
= 2H(d_i + M_i) + M_i
= (2H + 1)M_i + 2Hd_i
\le 2(H+1)M_i. 
\end{equation*}
Thus, since $M_1 \le 2(H+1)$, we have $M \le 2^{\sigma}(H+1)^{\sigma}$. 

Lemma~\ref{lem:balanced-height-subset} implies that 
\begin{equation} \label{eq:balanced-subset-density}
\begin{split}
\frac{|I|}{M}
& = 
\frac{2^\sigma \cdot \prod_{j=1}^{\sigma}(H - \alpha_j)}{M}
\ge
\prod_{j=1}^{\sigma}\frac{H - \alpha_j}{H+1}\\
& = 
\prod_{j=1}^{\sigma}\Big(1 - \frac{\alpha_j+1}{H+1}\Big)
\ge 
1 - \frac{\alpha([\sigma]) + \sigma}{H+1}
\ge 
1 - \frac{2 \cdot \alpha([\sigma])}{H+1}. 
\end{split}
\end{equation}
The first inequality of \eqref{eq:balanced-subset-density} 
follows from the fact that $M \le 2^{\sigma}(H+1)^{\sigma}$. 
The third inequality of \eqref{eq:balanced-subset-density} 
follows from the fact that 
$\alpha \in \mathbb{N}^{\sigma}$. 
The second inequality of \eqref{eq:balanced-subset-density} 
follows from the following claim and 
the fact that $\alpha_i < H$ for every integer $i \in [\sigma]$. 

\begin{claim} 
Assume that we are given real numbers $y_1,y_2,\dots,y_{\sigma}$ 
such that 
$0 \le y_1,y_2,\dots,y_{\sigma} < 1$.
Then 
$\prod_{j=1}^{\sigma}(1 - y_j) \ge 1 - \sum_{j=1}^{\sigma}y_j$. 
\end{claim}
\begin{proof}
First, we have 
$(1 - y_1)(1 - y_2) 
= 1 - y_1 - y_2 + y_1y_2 \ge 1 - y_1 - y_2$. 

Assume that $\prod_{j=1}^{j^{\prime}}(1 - y_j) \ge 1 - \sum_{j=1}^{j^{\prime}}y_j$
for some integer $j^{\prime} \in [\sigma-1]$. 
Since $1 - y_{j^{\prime}+1} \ge 0$, 
\begin{equation*}
\prod_{j=1}^{j^{\prime}+1}(1 - y_j)
\ge 
(1 - \sum_{j=1}^{j^{\prime}}y_j)(1 - y_{j^{\prime}+1}) 
= 1 - \sum_{j=1}^{j^{\prime}+1}y_j + y_{j^{\prime}+1}\sum_{j=1}^{j^{\prime}}y_j
\ge 1 - \sum_{j=1}^{j^{\prime}+1}y_j. 
\end{equation*}
This completes the proof. 
\end{proof}

Define ${\bf ave}$ as the average of the values $|\beta(i)|$ for the integers $i \in I$. 
Then  
\begin{equation*} 
\begin{split}
{\bf ave} 
& = 
\frac{\sum_{i \in I}|\beta(i)|}{|I|}
=
\frac{\sum_{\gamma \in \mathbb{S}^{\sigma}}
\sum_{i \in I_{\gamma}}|\beta(i)|}{2^\sigma \cdot \prod_{j=1}^{\sigma}(H - \alpha_j)}
=
\frac{\sum_{\gamma \in \mathbb{S}^{\sigma}}
\sum_{i \in I_{\gamma}}|\langle \alpha, \gamma \rangle/2|}{2^\sigma \cdot \prod_{j=1}^{\sigma}(H - \alpha_j)}\\
& = 
\frac{\sum_{\gamma \in \mathbb{S}^{\sigma}}
\prod_{j=1}^{\sigma}(H - \alpha_j)|\langle \alpha, \gamma \rangle/2|}{2^\sigma \cdot \prod_{j=1}^{\sigma}(H - \alpha_j)}
= 
\frac{\sum_{\gamma \in \mathbb{S}^{\sigma}}
|\langle \alpha, \gamma \rangle/2|}{2^\sigma}
= \frac{{\cal A}(\alpha)}{2^{\sigma}}. 
\end{split} 
\end{equation*}
Define $\overline{I} \coloneqq [M-1]_0 \setminus I$.
Then we can prove that $\overline{I} \neq \emptyset$ as follows. 
First, we have 
$2(H - \alpha_1) < 2H = M_1$.
Assume that 
$2^k \cdot \prod_{j=1}^{k}(H - \alpha_j)
< M_k$ for some integer $k \in [\sigma-1]$.
Then we have 
$2^{k+1} \cdot \prod_{j=1}^{k+1}(H - \alpha_j)
<2(H - \alpha_{k+1})M_k < M_{k+1}$.
Thus, 
$|I| = 2^{\sigma} \cdot \prod_{j=1}^{\sigma}(H - \alpha_j) < M$
and $\overline{I} \neq \emptyset$. 

Define
$\overline{{\bf ave}}$ as the average of the values $|\beta(i)|$ 
for the integers $i \in \overline{I}$. 
Then 
\begin{equation*}
\frac{T}{M}
= 
\frac{|I|}{M}
\cdot \frac{\sum_{i \in I}|\beta(i)|}{|I|} + 
\Big(1 - \frac{|I|}{M}\Big) \cdot \frac{\sum_{i \in \overline{I}}|\beta(i)|}{|\overline{I}|}
= 
\frac{|I|}{M}\cdot {\bf ave} + \Big(1 - \frac{|I|}{M}\Big)\cdot \overline{{\bf ave}}. 
\end{equation*}
Thus, 
\begin{equation*}
\begin{split}
\Big|\frac{T}{Q} - {\cal A}(\alpha)\Big|
& = 2^{\sigma}\Big|\frac{T}{M} - \frac{{\cal A}(\alpha)}{2^{\sigma}}\Big|
= 2^{\sigma}\Big|\frac{T}{M} - {\bf ave}\Big|
= 2^{\sigma}\Big(1 - \frac{|I|}{M}\Big)|\overline{{\bf ave}} - {\bf ave}|\\
& \le 2^{\sigma}\Big(1 - \frac{|I|}{M}\Big)\frac{\alpha([\sigma])}{2}
\le 2^{\sigma-1}\cdot \frac{2 \cdot \alpha([\sigma])}{H+1} \cdot \alpha([\sigma])
= \frac{2^{\sigma}(\alpha([\sigma]))^2}{H+1}
< 1,
\end{split}
\end{equation*}
where 
the first inequality follows from 
Lemma~\ref{lem:height-uniform-bound}, 
the second inequality follows from 
\eqref{eq:balanced-subset-density}, and 
the last strict inequality follows from 
$H = 2^{\sigma}(\alpha([\sigma]))^2$. 
This completes the proof.
\end{proof} 

We prove 
Lemmas~\ref{lem:height-uniform-bound} 
and \ref{lem:balanced-height-subset}. 
For each integer $k \in [\sigma]$ and each integer $i \in \mathbb{Z}_+$, 
we define 
$\xi_k(i) \coloneqq id_k \bmod M_k$. 
For each integer $k \in [\sigma]$, 
we define the function $\beta_k \colon \mathbb{Z}_+ \to \mathbb{R}$
as follows. 
Define $\beta_k(0) \coloneqq - \alpha([k]) / 2$. 
For each integer $i \in \mathbb{Z}_+$, we define $\beta_k(i+1)$ in 
such a way that 
\begin{equation*}
\beta_k(i+1) - \beta_k(i) = 
\begin{cases}
1 & \mbox{if $0 \le \xi_k(i) < \kappa_k$}\\
-1 & \mbox{if $M_k/2 \le \xi_k(i) < (M_k/2) + \kappa_k$}\\
0 & \mbox{otherwise}. 
\end{cases}
\end{equation*}
Notice that $\beta_{\sigma} = \beta$. 
For each integer $k \in [\sigma]$ and each integer $i \in \mathbb{Z}_+$, 
\begin{equation} \label{eq:height-increment-indicators} 
\begin{split}
\beta_k(i+1) - \beta_k(i)
& 
= 
{\bf 1}_{\{\xi_k(i) < \kappa_k\}} 
- 
{\bf 1}_{\{M_k/2 \le \xi_k(i) < (M_k/2) + \kappa_k\}} \\
& 
= 
1 + {\bf 1}_{\{\xi_k(i) < \kappa_k\}} 
- 
{\bf 1}_{\{M_k/2 \le \xi_k(i)\}}
- 
{\bf 1}_{\{\xi_k(i) < (M_k/2) + \kappa_k\}}. 
\end{split}
\end{equation}

For each integer $k \in [\sigma]$, 
we define the vector $\alpha^k \in \mathbb{N}^k$ by 
$\alpha^k_i \coloneqq \alpha_i$ for each integer $i \in [k]$. 
In what follows, we prove the following statements 
by induction on $k$. 
\begin{description}
\setlength{\parskip}{0mm} 
\setlength{\itemsep}{1.2mm} 
\item[(B1)]
For every integer $i \in [M_k-1]_0$, 
we have $|\beta_k(i)| \le \alpha([k]) / 2$. 
\item[(B2)]
There exists a subset $I_k \subseteq [M_k-1]_0$ satisfying the following conditions. 
\begin{description}
\setlength{\parskip}{0mm} 
\setlength{\itemsep}{1.2mm} 
\item[(B2-1)]
$|I_k| = 2^k \cdot \prod_{j=1}^{k}(H - \alpha_j)$. 
\item[(B2-2)]
$I_k$ can be partitioned into $\{I_{k,\gamma} \mid \gamma \in \mathbb{S}^k\}$
satisfying the following conditions. 
\begin{itemize}
\setlength{\parskip}{0mm} 
\setlength{\itemsep}{1.2mm} 
\item
For every vector $\gamma \in \mathbb{S}^k$, 
$|I_{k,\gamma}| = \prod_{j=1}^k(H - \alpha_j)$. 
\item
For every vector $\gamma \in \mathbb{S}^k$ and 
every integer $i \in I_{k,\gamma}$, 
$\beta_k(i) = \langle \alpha^k, \gamma \rangle/2$.
\item 
For every integer $i \in I_{k}$, 
$\beta_k(i+1) - \beta_k(i) = 0$.
\end{itemize}
\end{description}
\end{description}
Notice that 
Lemmas~\ref{lem:height-uniform-bound} 
and \ref{lem:balanced-height-subset}
follow from (B1) and (B2) for $k = \sigma$, 
respectively. 
The third condition of (B2-2) is 
not needed to prove Lemmas~\ref{lem:height-uniform-bound} 
and \ref{lem:balanced-height-subset}. 
This condition is only needed to prove (B2) 
by induction on $k$. 

Here we prove the following lemmas, 
which are needed in the proofs of (B1) and (B2). 

\begin{lemma} \label{lem:rotation-coprimality}
For every integer $k \in [\sigma]$, 
${\rm gcd}(M_k,d_k) = 1$, where 
${\rm gcd}(\cdot,\cdot)$ is the greatest common divisor
of two integers. 
\end{lemma}
\begin{proof}
Since $d_1 = 1$, ${\rm gcd}(M_1,d_1) = 1$.

Assume that ${\rm gcd}(M_k,d_k) = 1$
for some integer
$k \in [\sigma-1]$. 
Then since 
\begin{equation*}
{\rm gcd}(M_{k+1},d_{k+1})
= 
{\rm gcd}(2Hd_{k+1}+ M_k,d_{k+1})
= 
{\rm gcd}(M_k,d_{k+1})
= 
{\rm gcd}(M_k,M_k + d_k), 
\end{equation*}
${\rm gcd}(M_{k+1},d_{k+1}) = 1$ follows from the fact that 
${\rm gcd}(M_k,d_k) = 1$.
\end{proof} 

\begin{lemma} \label{lem:rotation-residue-permutation}
For every integer $k \in [\sigma]$ and 
every integer $z \in \mathbb{Z}_+$,
\begin{equation*}
\{\xi_k(i) \mid i \in \mathbb{Z}_+, \ z \le i < z + M_k\} = [M_k-1]_0.
\end{equation*}
\end{lemma}
\begin{proof}
Let $k$ be an integer in $[\sigma]$, and 
let $z$ be an integer in $\mathbb{Z}_+$. 
Assume that there exist distinct integers 
$i,j \in \mathbb{Z}$ such that 
$z \le i,j < z + M_k$ and 
$\xi_k(i) = \xi_k(j)$. 
Then $(i - j)d_k \equiv 0 \pmod {M_k}$.
This and Lemma~\ref{lem:rotation-coprimality} imply that 
$i - j \equiv 0 \pmod {M_k}$. 
However, since 
$z \le i,j < z + M_k$ and $i \neq j$, 
we have 
$0 < |i - j| < M_k$. 
This is a contradiction. 
\end{proof} 

\begin{lemma} \label{lem:height-periodicity}
For every integer $k \in [\sigma]$ and 
every integer $z \in \mathbb{Z}_+$,
$\beta_k(z + M_k) = \beta_k(z)$. 
\end{lemma}
\begin{proof}
Let $k$ be an integer in $[\sigma]$, and 
let $z$ be an integer in $\mathbb{Z}_+$. 
Lemma~\ref{lem:rotation-residue-permutation} implies that 
\begin{equation*}
\begin{split}
\beta_k(z + M_k) - \beta_k(z)
& = 
\sum_{i = z}^{z + M_k-1}(\beta_k(i+1) - \beta_k(i)) \\
& = 
\sum_{i = z}^{z + M_k-1}{\bf 1}_{\{\xi_k(i) < \kappa_k\}}
- 
\sum_{i = z}^{z + M_k-1}{\bf 1}_{\{M_k/2 \le \xi_k(i) < (M_k/2) + \kappa_k\}}\\
& = 
\sum_{i = 0}^{M_k-1}{\bf 1}_{\{i < \kappa_k\}}
- 
\sum_{i = 0}^{M_k-1}{\bf 1}_{\{M_k/2 \le  i < (M_k/2) + \kappa_k\}}\\
& = \kappa_k - ((M_k/2) + \kappa_k - 1 - M_k/2 + 1) = 0.
\end{split} 
\end{equation*}
This completes the proof. 
\end{proof} 

When $k = 1$, 
we have $\beta_1(0) = -\alpha_1/2$.
Furthermore, for each integer $i \in [M_1 - 1]_0$, 
\begin{equation*}
\beta_1(i+1) - \beta_1(i) = 
\begin{cases}
1 & \mbox{if $0 \le i < \alpha_1$}\\
-1 & \mbox{if $H \le i < H + \alpha_1$}\\
0 & \mbox{otherwise}. 
\end{cases}
\end{equation*}
Thus, (B1) follows from this. 
Furthermore, by defining 
\begin{equation*}
I_{1,(1)} \coloneqq \{\alpha_1,\alpha_1+1,\dots,H-1\}, \ \ \ 
I_{1,(-1)} \coloneqq \{H + \alpha_1,H + \alpha_1+1,\dots,M_1-1\}, 
\end{equation*}
we can prove that (B2) holds. 

From here, we assume that (B1) and (B2) hold for some integer $k \in [\sigma-1]$.
Then we prove that (B1) and (B2) hold for $k+1$. 
For each integer $i \in [M_k]_0$, we define 
\begin{equation*}
q_i \coloneqq \lfloor id_k/M_k \rfloor, \ \ \ 
r_i \coloneqq id_k - q_iM_k = \xi_k(i), \ \ \ 
t_i \coloneqq (2H+1)i + 2Hq_i. 
\end{equation*}

\begin{claim} \label{clm:time-block-partition}
$[M_{k+1}-1]_0 = \bigcup_{j=0}^{M_k-1}\{i \in \mathbb{Z}_+ \mid t_j \le i < t_{j+1}\}$. 
\end{claim}
\begin{proof}
Since $q_0 = 0$, $t_0 = 0$. 
Furthermore, since $q_{M_k} = d_k$, 
\begin{equation*}
t_{M_k} = (2H+1)M_k + 2Hd_k
= M_k + 2H(M_k + d_k) 
= M_k + 2Hd_{k+1} = M_{k+1}.
\end{equation*}
This completes the proof. 
\end{proof} 

Notice that, for every integer $i \in [M_k-1]_0$, 
\begin{equation*}
t_{i+1} - t_i = 2H + 1 + 2H \cdot {\bf 1}_{\{r_i + d_k \ge M_k\}}.
\end{equation*}
For each pair of integers $z,z^{\prime} \in \mathbb{Z}_+$, 
we define 
\begin{equation*}
\partial \beta_{k+1}(z;z^{\prime}) \coloneqq 
\beta_{k+1}(z^{\prime} + z + 1) - 
\beta_{k+1}(z^{\prime} + z).
\end{equation*}

\begin{claim} \label{clm:lifted-residue-identity}
For every integer $i \in [M_k]_0$, 
$t_id_{k+1} \equiv r_i \pmod {M_{k+1}}$. 
\end{claim}
\begin{proof}
Let $i$ be an integer in $[M_k]_0$. 
Since 
\begin{equation*}
\begin{split}
t_id_{k+1} - (i + q_i)M_{k+1} 
& =
((2H+1)i + 2Hq_i)d_{k+1} - (i + q_i)(2Hd_{k+1} + M_k)\\
& = i(d_{k+1} - M_k) - q_iM_k = id_k - q_iM_k = r_i,
\end{split}
\end{equation*}
this claim holds. 
\end{proof} 

\begin{claim} \label{clm:first-window-increment-pattern}
Let $i$ be an integer in $[M_k-1]_0$.
Then for every integer $z \in [2H]_0$, 
\begin{equation*} 
\partial \beta_{k+1}(z;t_i)
=
\begin{cases}
1 & \mbox{if $0 \le z < \alpha_{k+1}$} \\
{\bf 1}_{\{r_i < \kappa_k\}} & \mbox{if $z = \alpha_{k+1}$} \\
0 & \mbox{if $\alpha_{k+1} < z < H$ or $H + \alpha_{k+1} < z \le 2H$} \\
- {\bf 1}_{\{r_i \ge M_k/2\}} & \mbox{if $z = H$} \\
-1 & \mbox{if $H < z < H + \alpha_{k+1}$} \\
- {\bf 1}_{\{r_i < (M_k/2) + \kappa_k\}}
& \mbox{if $z = H + \alpha_{k+1}$}.
\end{cases}
\end{equation*}
\end{claim}
\begin{proof}
Let $z$ be an integer in $[2H]_0$.
Since 
$z \in [2H]_0$ and 
$r_i < M_k$, 
we have 
$r_i + z d_{k+1} < M_{k+1}$.
Thus, Claim~\ref{clm:lifted-residue-identity}
implies that 
$\xi_{k+1}(t_i + z) = r_i + zd_{k+1}$. 
In this proof, for notational simplicity, we use $d^{\prime}$ instead of $d_{k+1}$. 
In what follows, we use $r_i < M_k < d^{\prime}$ 
and $\kappa_k < M_k/2 < d^{\prime}$. 

Assume that 
$0 \le z < \alpha_{k+1}$. 
Then 
\begin{equation*}
r_i + zd^{\prime} < (z + 1)d^{\prime} \le \alpha_{k+1}d^{\prime} 
< \alpha_{k+1}d^{\prime} + \kappa_{k}
= \kappa_{k+1}. 
\end{equation*}
Thus, $\partial \beta_{k+1}(z;t_i) = 1$. 

Assume that 
$z = \alpha_{k+1}$. 
Then since 
$\xi_{k+1}(t_i + z) = r_i + \alpha_{k+1}d^{\prime}$, 
\begin{equation*}
\xi_{k+1}(t_i + z) < \kappa_{k+1} \ \ 
\mbox{if and only if} \ \  
r_i < \kappa_k.
\end{equation*} 
Thus, $\partial \beta_{k+1}(z;t_i) = {\bf 1}_{\{r_i < \kappa_k\}}$. 

Assume that 
$\alpha_{k+1} < z < H$. 
Then 
\begin{equation*}
\begin{split}
& r_i + zd^{\prime} \ge zd^{\prime} \ge \alpha_{k+1}d^{\prime} + d^{\prime} > \alpha_{k+1}d^{\prime} + \kappa_{k}
= \kappa_{k+1}\\
& r_i + zd^{\prime} < (z+1)d^{\prime} \le Hd^{\prime} < M_{k+1}/2. 
\end{split}
\end{equation*}
Thus, $\partial \beta_{k+1}(z;t_i) = 0$. 

Assume that 
$z = H$. 
Then since 
$\xi_{k+1}(t_i + z) = r_i + Hd^{\prime}$, 
\begin{equation*}
r_i < d^{\prime}
\le \alpha_{k+1}d^{\prime}
< \alpha_{k+1}d^{\prime} + (M_k/2) + \kappa_k.
\end{equation*}
Thus, 
\begin{equation*}
r_i + Hd^{\prime} 
< Hd^{\prime} + (M_k/2) + \alpha_{k+1}d^{\prime} + \kappa_k
= (M_{k+1}/2) + \kappa_{k+1}. 
\end{equation*}
Furthermore, 
\begin{equation*}
\xi_{k+1}(t_i + z) \ge M_{k+1}/2 \ \ 
\mbox{if and only if} \ \  
r_i \ge M_k/2.
\end{equation*} 
Thus, $\partial \beta_{k+1}(z;t_i) = - {\bf 1}_{\{r_i \ge M_k/2\}}$. 

Assume that 
$H < z < H + \alpha_{k+1}$. 
Then since $z \ge H + 1$, 
\begin{equation*}
r_i + zd^{\prime} 
\ge 
(H+1)d^{\prime} 
> 
Hd^{\prime} + (M_k/2).  
\end{equation*}
Furthermore, since $z \le H + \alpha_{k+1} - 1$, 
\begin{equation*}
r_i + zd^{\prime} 
< (z+1)d^{\prime} \le (H + \alpha_{k+1})d^{\prime}
< (M_{k+1}/2) + \kappa_{k+1}.
\end{equation*}
Thus, $\partial \beta_{k+1}(z;t_i) = -1$. 

Assume that 
$z = H + \alpha_{k+1}$. 
Since 
$\xi_{k+1}(t_i + z) = r_i + (H + \alpha_{k+1})d^{\prime}$, 
\begin{equation*}
r_i + (H + \alpha_{k+1})d^{\prime}
= Hd^{\prime} + \alpha_{k+1}d^{\prime} + r_i
\ge Hd^{\prime} + d^{\prime} 
> Hd^{\prime} + (M_k/2) = M_{k+1}/2. 
\end{equation*} 
Furthermore,
\begin{equation*}
\xi_{k+1}(t_i + z) < (M_{k+1}/2) + \kappa_{k+1} \ \ 
\mbox{if and only if} \ \  
r_i < (M_k/2) + \kappa_k.
\end{equation*} 
Thus, $\partial \beta_{k+1}(z;t_i) = - {\bf 1}_{\{r_i < (M_k/2) + \kappa_k\}}$. 

Assume that 
$H + \alpha_{k+1} < z \le 2H$. 
Then 
\begin{equation*}
\begin{split}
r_i + zd^{\prime}
& \ge (H + \alpha_{k+1} + 1)d^{\prime}
= Hd^{\prime} + \alpha_{k+1}d^{\prime} + d^{\prime}
> Hd^{\prime} + \alpha_{k+1}d^{\prime} + M_k\\
& 
> Hd^{\prime} + \alpha_{k+1}d^{\prime} + (M_k/2) + \kappa_k
= (M_{k+1}/2) + \kappa_{k+1}. 
\end{split}
\end{equation*} 
Thus, $\partial \beta_{k+1}(z;t_i) = 0$. 
This completes the proof. 
\end{proof}

\begin{claim} \label{clm:second-window-increment-pattern}
Let $i$ be an integer in $[M_k-1]_0$ such that $r_i + d_k \ge M_k$.
Furthermore, we define $\widehat{t}_i \coloneqq t_i + 2H + 1$. 
Then for every integer $z \in [2H-1]_0$, 
\begin{equation*} 
\partial \beta_{k+1}(z;\widehat{t}_i)
=
\begin{cases}
1 & \mbox{if $0 \le z < \alpha_{k+1}$} \\
0 & \mbox{if $\alpha_{k+1} \le z < H$ or $H + \alpha_{k+1} \le z < 2H$} \\
- 1 & \mbox{if $H \le z < H + \alpha_{k+1}$}.
\end{cases}
\end{equation*}
\end{claim}
\begin{proof}
In what follows, 
for notational simplicity, we use $d^{\prime}$ instead of $d_{k+1}$.

Claim~\ref{clm:lifted-residue-identity} implies 
that 
\begin{equation*}
\widehat{t}_i d^{\prime} 
\equiv r_i + (2H+1)d^{\prime} 
= r_i + d^{\prime} + M_{k+1} - M_k 
\equiv r_i + d^{\prime} - M_k
= r_i + d_k
\pmod {M_{k+1}}.
\end{equation*}
Thus, since $M_{k+1} > 2Hd^{\prime}$, 
for every integer $z \in [2H-1]_0$, 
\begin{equation*}
r_i + d_k + zd^{\prime} 
< M_k + d_k + zd^{\prime}
= (z+1)d^{\prime}
< M_{k+1}.
\end{equation*}
This implies that  
$\xi_{k+1}(\widehat{t}_i + z) = r_i + d_k + zd^{\prime}$
for every integer $z \in [2H-1]_0$.

Assume that 
$0 \le z < \alpha_{k+1}$.
Then since $r_i + d_k < M_k + d_k = d^{\prime}$, 
\begin{equation*}
r_i + d_k + zd^{\prime} < (z + 1)d^{\prime} \le \alpha_{k+1}d^{\prime} 
< \alpha_{k+1}d^{\prime} + \kappa_{k}
= \kappa_{k+1}. 
\end{equation*}
Thus, $\partial \beta_{k+1}(z;\widehat{t}_i) = 1$. 

Assume that 
$\alpha_{k+1} \le z < H$.
Recall the assumption that 
$r_i + d_k \ge M_k$. 
Since $M_k > \kappa_k$, 
\begin{equation*}
\begin{split}
& r_i + d_k + zd^{\prime} \ge 
r_i + d_k + \alpha_{k+1}d^{\prime} \ge M_k + \alpha_{k+1}d^{\prime} 
> \kappa_{k+1}\\
& r_i + d_k + zd^{\prime} < (z+1)d^{\prime} \le Hd^{\prime} < M_{k+1}/2. 
\end{split}
\end{equation*}
Thus, $\partial \beta_{k+1}(z;\widehat{t}_i) = 0$. 

Assume that 
$H \le z < H + \alpha_{k+1}$.
Then since $r_i + d_k \ge M_k$ and $z \ge H$, we have 
\begin{equation*}
r_i + d_k + zd^{\prime} \ge M_k + Hd^{\prime} 
> (M_k/2) + Hd^{\prime} = M_{k+1}/2. 
\end{equation*}
Since $r_i + d_k < d^{\prime}$ and $z \le H + \alpha_{k+1} - 1$, we have 
\begin{equation*}
r_i + d_k + zd^{\prime} < (z+1)d^{\prime} 
< (H + \alpha_{k+1})d^{\prime} + 
(M_k/2) + \kappa_k
= (M_{k+1}/2) + \kappa_{k+1}.
\end{equation*}
Thus, $\partial \beta_{k+1}(z;\widehat{t}_i) = -1$. 

Assume that 
$H + \alpha_{k+1} \le z < 2H$.
Since $r_i + d_k \ge M_k > (M_k/2) + \kappa_k$,  
\begin{equation*}
r_i + d_k + zd^{\prime} 
\ge r_i + d_k + (H + \alpha_{k+1})d^{\prime}
> (H + \alpha_{k+1})d^{\prime} + (M_k/2) + \kappa_k.
\end{equation*}
Thus, $\partial \beta_{k+1}(z;\widehat{t}_i) = 0$. 
\end{proof} 

\begin{claim} \label{clm:lifted-height-recurrence}
Let $i$ be an integer in $[M_k-1]_0$.
\begin{description}
\setlength{\parskip}{0mm} 
\setlength{\itemsep}{1.2mm} 
\item[(C1)]
$\beta_{k+1}(t_{i+1}) - \beta_{k+1}(t_i) = \beta_k(i+1) - \beta_k(i)$.
\item[(C2)]
$\beta_{k+1}(t_i) = \beta_k(i) - (\alpha_{k+1}/2)$.  
\end{description}
\end{claim}
\begin{proof}
{\bf (C1)}
Claim~\ref{clm:first-window-increment-pattern} and \eqref{eq:height-increment-indicators} imply that 
\begin{equation} \label{eq:lifted-increment-sum}
\begin{split}
& \sum_{z \in [2H]_0}\partial \beta_{k+1}(z;t_i) 
= \alpha_{k+1} + {\bf 1}_{\{r_i < \kappa_k\}} 
- {\bf 1}_{\{r_i \ge M_k/2\}} - (\alpha_{k+1}-1) - {\bf 1}_{\{r_i < (M_k/2) + \kappa_k\}}\\
& \ \ \ \ \ 
= 1 + {\bf 1}_{\{r_i < \kappa_k\}} 
- {\bf 1}_{\{r_i \ge M_k/2\}} - {\bf 1}_{\{r_i < (M_k/2) + \kappa_k\}}
= \beta_k(i+1) - \beta_k(i).
\end{split}
\end{equation}

First, we assume that $r_i + d_k < M_k$. 
Then $t_{i+1} - t_i = 2H+1$.
Thus,  \eqref{eq:lifted-increment-sum} 
implies that 
\begin{equation*}
\beta_{k+1}(t_{i+1}) - \beta_{k+1}(t_i)
=
\sum_{z \in [2H]_0}\partial \beta_{k+1}(z;t_i) 
= \beta_k(i+1) - \beta_k(i). 
\end{equation*}

Next, we assume that 
$r_i + d_k \ge M_k$.
Then $t_{i+1} - t_i = 4H+1$. 
Claim~\ref{clm:second-window-increment-pattern}
implies that 
\begin{equation*} 
\sum_{z \in [4H] \setminus [2H]}\partial \beta_{k+1}(z;t_i) = 
\sum_{z \in [2H-1]_0}\partial \beta_{k+1}(z;\widehat{t}_i) = 
\alpha_{k+1} - \alpha_{k+1} = 0.
\end{equation*}
Thus, 
\eqref{eq:lifted-increment-sum} 
implies that 
\begin{equation*} 
\beta_{k+1}(t_{i+1}) - \beta_{k+1}(t_i)
=
\sum_{z \in [4H]_0}\partial \beta_{k+1}(z;t_i) 
=
\sum_{z \in [2H]_0}\partial \beta_{k+1}(z;t_i) 
= \beta_k(i+1) - \beta_k(i). 
\end{equation*}
This completes the proof.

{\bf (C2)}
Since $t_0 = 0$, (C1) implies that 
\begin{equation*}
\begin{split}
\beta_{k+1}(t_i) 
& = \beta_{k+1}(t_0) + \sum_{j=0}^{i-1}(\beta_{k+1}(t_{j+1}) - \beta_{k+1}(t_j))\\
& = \beta_{k+1}(0) + \sum_{j=0}^{i-1}(\beta_k(j+1) - \beta_k(j))
= \beta_{k+1}(0) + \beta_k(i) - \beta_k(0) \\ 
& = \beta_k(i) - (\alpha([k+1])/2) + (\alpha([k])/2)
= \beta_k(i) - (\alpha_{k+1})/2.
\end{split}
\end{equation*}
This completes the proof. 
\end{proof}

We are now ready to prove 
(B1) and (B2).

{\bf (B1)} 
In order to prove (B1), 
it suffices to prove that,
for every integer $i \in [M_k-1]_0$ and 
every integer 
$j \in \mathbb{Z}_+$ such that $t_i \le j < t_{i+1}$, 
we have 
\begin{equation} \label{eq:lifted-height-range}
\min\{\beta_k(i),\beta_k(i+1)\} - (\alpha_{k+1}/2) 
\le 
\beta_{k+1}(j)
\le
\max\{\beta_k(i),\beta_k(i+1)\} + (\alpha_{k+1}/2). 
\end{equation} 
Recall that 
the induction hypothesis implies that  
$|\beta_k(i)|,|\beta_k(i+1)| \le \alpha([k])/2$
for every integer $i \in [M_k-1]_0$.
Thus, since Lemma~\ref{lem:height-periodicity} implies that 
$\beta_k(0) = \beta_k(M_k)$,
if \eqref{eq:lifted-height-range} holds, then 
the induction hypothesis and 
Claim~\ref{clm:time-block-partition} complete the proof of (B1). 

Let $i$ be an integer in $[M_k-1]_0$. 
First, we assume that $r_i + d_k < M_k$. 
Claim~\ref{clm:first-window-increment-pattern} and 
(C2) of Claim~\ref{clm:lifted-height-recurrence}
imply that 
\begin{equation} \label{eq:lifted-height-maximum}
\max_{z \in [2H]_0}\beta_{k+1}(t_i + z) = 
\beta_{k+1}(t_i) + \alpha_{k+1} + {\bf 1}_{\{r_i < \kappa_k\}}
=  
\beta_k(i) + (\alpha_{k+1}/2) + {\bf 1}_{\{r_i < \kappa_k\}}. 
\end{equation} 
If $r_i < \kappa_k$, then 
${\bf 1}_{\{r_i < \kappa_k\}} = 1
= \beta_k(i+1) - \beta_k(i)$.
If $r_i \ge \kappa_k$, then 
${\bf 1}_{\{r_i < \kappa_k\}} = 0$.
Thus, 
\eqref{eq:lifted-height-maximum} is at most 
$\max\{\beta_k(i),\beta_k(i+1)\} + (\alpha_{k+1}/2)$. 

Similarly, 
Claim~\ref{clm:first-window-increment-pattern},  
(C2) of Claim~\ref{clm:lifted-height-recurrence}, and \eqref{eq:height-increment-indicators} 
imply that 
\begin{equation*} 
\begin{split}
\min_{z \in [2H]_0}\beta_{k+1}(t_i + z) 
& = 
\beta_{k+1}(t_i) + \min\{0, 1 + {\bf 1}_{\{r_i < \kappa_k\}} - {\bf 1}_{\{r_i \ge M_k/2\}}
- {\bf 1}_{\{r_i < (M_k/2) + \kappa_k\}}\} \\
& = 
\beta_k(i) - (\alpha_{k+1}/2) + \min\{0, \beta_k(i+1) - \beta_k(i)\} \\
& = \min\{\beta_k(i),\beta_k(i+1)\} - (\alpha_{k+1}/2). 
\end{split} 
\end{equation*}
This completes the proof. 

Next, we assume that $r_i + d_k \ge M_k$. 
Claims~\ref{clm:first-window-increment-pattern}, \ref{clm:second-window-increment-pattern} and 
(C2) of Claim~\ref{clm:lifted-height-recurrence}
imply that 
\begin{equation*} 
\max_{z \in [4H]_0}\beta_{k+1}(t_i + z) = 
\beta_{k+1}(t_i) + \alpha_{k+1} + {\bf 1}_{\{r_i < \kappa_k\}}. 
\end{equation*} 
Furthermore, 
Claims~\ref{clm:first-window-increment-pattern}, \ref{clm:second-window-increment-pattern} and 
(C2) of Claim~\ref{clm:lifted-height-recurrence}
imply that 
\begin{equation*} 
\min_{z \in [4H]_0}\beta_{k+1}(t_i + z) 
= 
\beta_{k+1}(t_i) + \min\{0, 1 + {\bf 1}_{\{r_i < \kappa_k\}} - {\bf 1}_{\{r_i \ge M_k/2\}}
- {\bf 1}_{\{r_i < (M_k/2) + \kappa_k\}}\}. 
\end{equation*} 
Thus, we can prove this case in the same way as in the case where 
$r_i + d_k < M_k$. 

{\bf (B2)} 
Next, we prove (B2).
For each integer $i \in I_k$, 
we define 
\begin{equation*}
\begin{split}
J^+_i & \coloneqq 
\{t_i + \alpha_{k+1} + {\bf 1}_{\{r_i < M_k/2\}} + z \mid 
z \in [H  - \alpha_{k+1} -1]_0\} \\
J^-_i & \coloneqq 
\{t_i + H + \alpha_{k+1} + 1 + z \mid 
z \in [H  - \alpha_{k+1} -1]_0\}.
\end{split}
\end{equation*}
Notice that, 
for every integer $i \in I_k$,
since  
\begin{equation*}
t_i + \alpha_{k+1} + {\bf 1}_{\{r_i < M_k/2\}} + H  - \alpha_{k+1} -1
\le t_i + H < t_i + H + \alpha_{k+1} + 1, 
\end{equation*} 
$J^+_i \cap J^-_i = \emptyset$.
Furthermore, for every integer $i \in I_k$, 
\begin{equation*}
\begin{split}
& t_i < t_i + \alpha_{k+1} + {\bf 1}_{\{r_i < M_k/2\}} + H  - \alpha_{k+1} -1
\le t_i + H < t_{i+1},\\
& t_i < t_i + H + \alpha_{k+1} + 1 +H  - \alpha_{k+1} -1
= t_i + 2H < t_{i+1}. 
\end{split}
\end{equation*}
Thus, for every pair of distinct integers $i,j \in I_k$, 
$(J^+_i \cup J^-_i) \cap (J^+_j \cup J^-_j) = \emptyset$. 

For each vector $\gamma \in \mathbb{S}^k$, 
we define vectors $\gamma^+, \gamma^- \in \mathbb{S}^{k+1}$
in such a way that 
\begin{equation*}
\begin{cases}
\mbox{$\gamma^+(i) = \gamma^-(i) = \gamma(i)$ for every integer $i \in [k]$}\\ 
\gamma^+(k+1) = 1, \ \ \gamma^-(k+1) = -1.
\end{cases}
\end{equation*}
For each vector $\gamma \in \mathbb{S}^k$, we define 
\begin{equation*}
I_{k+1,\gamma^+} \coloneqq 
\bigcup_{i \in I_{k,\gamma}}J^+_i, \ \ \ \ 
I_{k+1,\gamma^-} \coloneqq 
\bigcup_{i \in I_{k,\gamma}}J^-_i, \ \ \ 
I_{k+1} \coloneqq 
\bigcup_{\gamma \in \mathbb{S}^k}
(I_{k+1,\gamma^+} \cup I_{k+1,\gamma^-}). 
\end{equation*}
Then 
$\{I_{k+1,\gamma} \mid \gamma \in \mathbb{S}^{k+1}\}$
is clearly a partition of $I_{k+1}$.
For every vector $\gamma \in \mathbb{S}^k$, 
\begin{equation*}
|I_{k+1,\gamma^+}| = 
|I_{k+1,\gamma^-}| = 
(H - \alpha_{k+1})|I_{k,\gamma}|
= \prod_{j=1}^{k+1}(H - \alpha_j). 
\end{equation*}
Furthermore, $|I_{k+1}| = 2^{k+1}\prod_{j=1}^{k+1}(H - \alpha_j)$. 

In what follows, we fix a vector $\gamma \in \mathbb{S}^k$ and
an integer $i \in I_{k,\gamma}$. 
Since $i \in I_k$, the induction hypothesis 
implies that 
$\beta_k(i+1) - \beta_k(i) = 0$.
This implies that 
${\bf 1}_{\{r_i < \kappa_k\}} = 0$.

First, we consider $J^+_i$.
Assume that $r_i < M_k/2$. 
In this case, 
\begin{equation*}
J^+_i = \{t_i + z \mid z \in \mathbb{Z}_+, \ \alpha_{k+1} < z \le H\}.
\end{equation*}
For every integer $z \in \mathbb{Z}_+$ such that 
$\alpha_{k+1} < z \le H$,
since ${\bf 1}_{\{r_i < \kappa_k\}} = 0$, 
it follows from 
Claim~\ref{clm:first-window-increment-pattern}, 
(C2) of Claim~\ref{clm:lifted-height-recurrence}, and 
the induction hypothesis that 
\begin{equation} \label{eq:positive-plateau-identity}
\begin{split}
& \beta_{k+1}(t_i + z) 
= 
\beta_{k+1}(t_i) + 
\alpha_{k+1} + {\bf 1}_{\{r_i < \kappa_k\}}
= \beta_k(i) + (\alpha_{k+1}/2) 
= \langle \alpha^{k+1}, \gamma^+ \rangle/2,\\
& \beta_{k+1}(t_i + z + 1) - 
\beta_{k+1}(t_i + z) 
= 
\partial\beta_{k+1}(z;t_i) = 0. 
\end{split}
\end{equation}
Notice that we use $r_i < M_k/2$ 
to prove that $\partial\beta_{k+1}(H;t_i) = 0$. 

Assume that $r_i \ge M_k/2$. 
In this case, 
\begin{equation*}
J^+_i = \{t_i + z \mid z \in \mathbb{Z}_+, \ \alpha_{k+1} \le z < H\}.
\end{equation*}
For every integer $z \in \mathbb{Z}_+$
such that $\alpha_{k+1} \le z < H$,
it follows from Claim~\ref{clm:first-window-increment-pattern}, 
(C2) of Claim~\ref{clm:lifted-height-recurrence}, and 
the induction hypothesis that 
\eqref{eq:positive-plateau-identity} holds in this case. 
Notice that we use ${\bf 1}_{\{r_i < \kappa_k\}} = 0$ 
to prove that 
$\partial\beta_{k+1}(\alpha_{k+1};t_i) = 0$. 

Next, we consider $J^-_i$. 
Notice that 
\begin{equation*}
J^-_i = \{t_i + z \mid z \in \mathbb{Z}_+, H + \alpha_{k+1} < z \le 2H\}.
\end{equation*}
Since
$\beta_k(i+1) - \beta_k(i) = 0$, 
Claim~\ref{clm:first-window-increment-pattern}, 
(C2) of Claim~\ref{clm:lifted-height-recurrence}, and 
the induction hypothesis imply that 
\begin{equation*} 
\begin{split}
& \beta_{k+1}(t_i + z) 
= 
\beta_{k+1}(t_i) + 1 + {\bf 1}_{\{r_i < \kappa_k\}}
- 
{\bf 1}_{\{M_k/2 \le r_i\}}
- 
{\bf 1}_{\{r_i < (M_k/2) + \kappa_k\}}\\
& \ \ \ \ \ \ \ \ \ \ \ \ \ \ \ 
= 
\beta_{k+1}(t_i) + \beta_k(i+1) - \beta_k(i)\\
& \ \ \ \ \ \ \ \ \ \ \ \ \ \ \ 
= \beta_k(i) -  (\alpha_{k+1}/2) 
= \langle \alpha^{k+1}, \gamma^- \rangle/2\\
& \beta_{k+1}(t_i + z + 1) - 
\beta_{k+1}(t_i + z) 
= 
\partial\beta_{k+1}(z;t_i) = 0. 
\end{split}
\end{equation*}
This completes the proof. 

\section{Proof of Lemma~\ref{lem:exact-dynamic-flow-cost}}

In order to prove Lemma~\ref{lem:exact-dynamic-flow-cost}, 
we first introduce a \emph{canonical schedule}.
Define 
\begin{equation*}
{\cal D} \coloneqq \{0,1,\dots,W - 1\}, \ \ \ \ 
{\cal A} \coloneqq \{\kappa, \kappa+1, \dots, W + \kappa - 1\}.
\end{equation*} 
Then a mapping $\zeta \colon {\cal D} \to \{-1,0,1,2\}$ is called 
a canonical schedule if
\begin{equation} \label{eq:canonical-arrival-bijection}
\{z + \Delta_{\zeta(z)} \mid z \in {\cal D}\} = {\cal A}. 
\end{equation}
Notice that since 
$|{\cal D}| = |{\cal A}|$, 
\eqref{eq:canonical-arrival-bijection}
holds if and only if 
$z + \Delta_{\zeta(z)} \in {\cal A}$ 
for every integer $z \in {\cal D}$ 
and 
$z + \Delta_{\zeta(z)} \neq z^{\prime} + \Delta_{\zeta(z^{\prime})}$ 
holds
for every pair of distinct integers $z,z^{\prime} \in {\cal D}$.

The following lemma plays an important role in 
the proof of Lemma~\ref{lem:exact-dynamic-flow-cost}. 
We give the proof of 
Lemma~\ref{lem:canonical-schedule-and-potential} in
Section~\ref{sec:canonical-schedule-potential-proof}. 

\begin{lemma} \label{lem:canonical-schedule-and-potential}
There exists a canonical schedule $\zeta$. 
In addition, 
there exists a potential function $\psi \colon \mathbb{Z} \to \mathbb{Z}$
satisfying the following conditions. 
\begin{description}
\setlength{\parskip}{0mm} 
\setlength{\itemsep}{1.2mm} 
\item[(P1)]
$0 \le \psi(z) \le M/2$ for every integer $z \in \mathbb{Z}$. 
\item[(P2)]
$\psi(z+\Delta_i) - \psi(z) \le \omega_i$ for every 
integer $z \in \mathbb{Z}$ and every integer $i \in \{-1,0,1,2\}$. 
\item[(P3)]
$\psi(z+\Delta_{\zeta(z)}) - \psi(z) = \omega_{\zeta(z)}$ for every 
integer $z \in {\cal D}$. 
\item[(P4)]
$\psi({\cal A}) - \psi({\cal D}) = T$. 
\end{description}
\end{lemma}

From here, we prove Lemma~\ref{lem:exact-dynamic-flow-cost}
by using Lemma~\ref{lem:canonical-schedule-and-potential}. 
Let $\zeta$, $\psi$ be the canonical schedule and 
the potential function in Lemma~\ref{lem:canonical-schedule-and-potential}. 

Define the function $\Phi \colon \mathbb{Z} \to \mathbb{Z}$ by 
\begin{equation*}
\Phi(z) \coloneqq M(W - 1 - z) + \psi(z). 
\end{equation*}
Then (P1) of Lemma~\ref{lem:canonical-schedule-and-potential} implies that 
\begin{equation*}
\forall z \in \mathbb{Z} \colon 
\Phi(z + 1) - \Phi(z) = 
-M + \psi(z+1) - \psi(z) \le -M/2 < 0. 
\end{equation*}
This implies that 
$\Phi$ is strictly decreasing. 

\begin{claim} \label{clm:monotone-weighted-prefixes}
Assume that we are given functions $p_1,p_2 \colon [\Theta]_0 \to \mathbb{R}$
such that $p_1([\theta]_0) \ge p_2([\theta]_0)$ for every 
integer $\theta \in [\Theta]_0$ and 
$p_1([\Theta]_0) = p_2([\Theta]_0)$. 
Then 
\begin{equation*}
\sum_{\theta \in [\Theta]_0}\Phi(\theta)p_1(\theta) \ge 
\sum_{\theta \in [\Theta]_0}\Phi(\theta)p_2(\theta). 
\end{equation*}
\end{claim}
\begin{proof}
Since $\Phi$ is strictly decreasing and $p_1([\Theta]_0) = p_2([\Theta]_0)$,
we have  
\begin{equation*}
\begin{split}
& \sum_{\theta \in [\Theta]_0}\Phi(\theta)(p_1(\theta) - p_2(\theta)) \\
& = \Phi(\Theta)(p_1([\Theta]_0) - p_2([\Theta]_0))
+ \sum_{\theta \in [\Theta-1]_0}(\Phi(\theta) - \Phi(\theta+1))(p_1([\theta]_0) 
- p_2([\theta]_0))
\ge 0.
\end{split} 
\end{equation*}
This completes the proof. 
\end{proof} 

Let $f$ be an element in $\mathcal{F}$. 
Then we prove that ${\bf Cost}(f) \ge \Gamma + T$.

First, we have 
$F \le \partial f(s^+,\Theta) 
= \sum_{\theta = 0}^{F-1} f((v_2,s^-),\theta) \le F$, 
where the last inequality follows from the fact that 
${\bf cap}((v_2,s^-)) = 1$.
Thus, $f((v_2,s^-),\theta) = 1$ for every 
integer $\theta \in [\Theta]_0$. 
Define the arcs $a_{-1},a_0,a_1,a_2 \in A$ by 
\begin{equation*}
a_{-1} \coloneqq (v_4,v_2), \ \ 
a_0 \coloneqq (v_1,v_2), \ \ 
a_1 \coloneqq (v_4,v_3), \ \ 
a_2 \coloneqq (v_1,v_3). 
\end{equation*}
For each integer $\theta \in [\Theta]_0$, we define 
\begin{equation*}
y_1(\theta) \coloneqq f((s^+,v_1),\theta), \ \ 
y_2(\theta) \coloneqq f((s^+,v_2), \theta), \ \ 
y_2^-(\theta) \coloneqq 1 - y_2(\theta).
\end{equation*}
Furthermore, 
for each integer $\theta \in [\Theta]_0$, we define 
\begin{equation*}
E(\theta) \coloneqq \sum_{i \in \{-1,0,1,2\}}f(a_i,\theta), \ \ 
E^-(\theta) \coloneqq \sum_{i \in \{-1,0,1,2\} \colon \theta \ge \Delta_i}f(a_i,\theta - \Delta_i).
\end{equation*}
Then (D2) implies that
$y_1([\theta]_0) \ge E([\theta]_0)$
for every 
integer 
$\theta \in [\Theta]_0$.
Furthermore, (D3) implies that 
$y_1([\Theta]_0) = E([\Theta]_0)$. 
Since $f((v_2,s^-),\theta) = 1$ for every 
integer $\theta \in [\Theta]_0$, 
(D2) implies that
\begin{equation} \label{eq:cumulative-arrival-bound}
\forall \theta \in [\Theta]_0 \colon 
E^-([\theta]_0) + y_2([\theta]_0) \ge \theta + 1.
\end{equation}
Thus, 
for every 
integer $\theta \in [\Theta]_0$, 
since $\theta + 1 - y_2([\theta]_0) = y_2^-([\theta]_0)$, 
$E^-([\theta]_0) \ge y_2^-([\theta]_0)$.
Since \eqref{eq:cumulative-arrival-bound} holds with 
equality for $\theta = \Theta$, 
$E^-([\Theta]_0) = y_2^-([\Theta]_0)$.
Thus, Claim~\ref{clm:monotone-weighted-prefixes}
implies that 
\begin{equation} \label{eq:weighted-flow-inequalities}
\sum_{\theta \in [\Theta]_0}\Phi(\theta)y_1(\theta) \ge 
\sum_{\theta \in [\Theta]_0}\Phi(\theta)E(\theta), \ \ \ 
\sum_{\theta \in [\Theta]_0}\Phi(\theta)E^-(\theta) \ge 
\sum_{\theta \in [\Theta]_0}\Phi(\theta)y_2^-(\theta). 
\end{equation}

For every integer $\theta \in [\Theta]_0$ and 
every integer $i \in \{-1,0,1,2\}$, (P2) implies that 
\begin{equation*}
c_i = 
M(F - \Delta_i) + \omega_i 
\ge 
M(F - \Delta_i) + \psi(\theta + \Delta_i) - \psi(\theta) 
 =
MF + \Phi(\theta + \Delta_i) - \Phi(\theta) .
\end{equation*}
Define 
\begin{equation*}
G \coloneqq \sum_{i \in \{-1,0,1,2\}}
\sum_{\theta \in [\Theta]_0}
f(a_i,\theta).
\end{equation*}
Notice that 
(D1) implies that, 
for every integer $i \in \{-1,0,1,2\}$
and every integer $\theta \in [\Theta]_0$ such that 
$\theta + \Delta_i > \Theta$, 
we have $f(a_i,\theta) = 0$. 
Thus, \eqref{eq:weighted-flow-inequalities} implies that 
\begin{equation*}
\begin{split}
& \sum_{a \in A \setminus \{(s^+,v_2)\}}
\sum_{\theta \in [\Theta]_0}
{\bf cost}(a) \cdot f(a,\theta) 
=  
\sum_{i \in \{-1,0,1,2\}}
\sum_{\theta \in [\Theta]_0}
c_i \cdot f(a_i,\theta) \\
& 
\ \ \ \ \ \ \ \ \ \ 
\ge 
MFG
+ 
\sum_{i \in \{-1,0,1,2\}}
\sum_{\theta \in [\Theta]_0}
\Phi(\theta + \Delta_i)
f(a_i,\theta)
-
\sum_{i \in \{-1,0,1,2\}}
\sum_{\theta \in [\Theta]_0}
\Phi(\theta)
f(a_i,\theta)\\
& 
\ \ \ \ \ \ \ \ \ \ 
= 
MFG
+ 
\sum_{i \in \{-1,0,1,2\}}
\sum_{\theta \in [\Theta-\Delta_i]_0}
\Phi(\theta + \Delta_i)
f(a_i,\theta)
-
\sum_{\theta \in [\Theta]_0}
\Phi(\theta)
\sum_{i \in \{-1,0,1,2\}}
f(a_i,\theta)\\
& 
\ \ \ \ \ \ \ \ \ \ 
= 
MFG
+ 
\sum_{i \in \{-1,0,1,2\}}
\sum_{\theta = \Delta_i}^{\Theta}
\Phi(\theta)
f(a_i,\theta - \Delta_i)
-
\sum_{\theta \in [\Theta]_0}
\Phi(\theta)E(\theta)\\
& 
\ \ \ \ \ \ \ \ \ \ 
= 
MFG
+ 
\sum_{\theta \in [\Theta]_0}\Phi(\theta)
\sum_{i \in \{-1,0,1,2\} \colon \theta \ge \Delta_i}
f(a_i,\theta - \Delta_i)
-
\sum_{\theta \in [\Theta]_0}
\Phi(\theta)E(\theta)\\
& 
\ \ \ \ \ \ \ \ \ \ 
= 
MFG
+ 
\sum_{\theta \in [\Theta]_0}\Phi(\theta)E^-(\theta)
-
\sum_{\theta \in [\Theta]_0}\Phi(\theta)E(\theta)\\
& 
\ \ \ \ \ \ \ \ \ \ 
\ge 
MFG
+ 
\sum_{\theta \in [\Theta]_0}\Phi(\theta)y_2^-(\theta)
-
\sum_{\theta \in [\Theta]_0}\Phi(\theta)y_1(\theta).
\end{split}
\end{equation*}
Thus, since 
$G = E^-([\Theta]_0) = y_2^-([\Theta]_0)$
and $y_2([\Theta]_0) = F - G$, we have 
\begin{equation} \label{eq:flow-cost-lower-bound}
\begin{split}
& 
{\bf Cost}(f) 
\ge 
2MW \cdot y_2([\Theta]_0) 
+ 
MFG
+ 
\sum_{\theta \in [\Theta]_0}\Phi(\theta)y_2^-(\theta)
-
\sum_{\theta \in [\Theta]_0}\Phi(\theta)y_1(\theta) \\ 
& 
\ \ \ \ \ \ \ \ \ \ 
= 2MWF
-
\sum_{\theta \in [\Theta]_0}\Phi(\theta)y_1(\theta)
+ 
\sum_{\theta \in [\Theta]_0}\Phi(\theta)y_2^-(\theta)
- 2MWG + MFG\\
& 
\ \ \ \ \ \ \ \ \ \ 
= 2MWF
-
\sum_{\theta \in [\Theta]_0}\Phi(\theta)y_1(\theta)
+ 
\sum_{\theta \in [\Theta]_0}\Phi(\theta)y_2^-(\theta)
- 2MWG + M(W + \kappa)G\\
& 
\ \ \ \ \ \ \ \ \ \ 
= 2MWF
-
\sum_{\theta \in [\Theta]_0}\Phi(\theta)y_1(\theta)
+ 
\sum_{\theta \in [\Theta]_0}(\Phi(\theta)
- M(W - \kappa))
y_2^-(\theta).
\end{split} 
\end{equation}
The definition of $\Phi$ and (P1) imply that 
$\Phi(z) \ge 0$ for every integer $z \in [W-1]_0$, 
and 
$\Phi(z) < 0$ for every integer $z \in \mathbb{Z}_+$ 
such that $W \le z < F$. 
Thus, 
since $y_1(\theta) \le 1$ for every integer $\theta \in [\Theta]_0$, 
\begin{equation*}
-
\sum_{\theta \in [\Theta]_0}\Phi(\theta)y_1(\theta) \ge 
- \sum_{\theta \in [W-1]_0}\Phi(\theta).  
\end{equation*}
Furthermore, (P1) implies that, for every integer $\theta \in [\kappa-1]_0$,  
\begin{equation*}
\Phi(\theta) - M(W - \kappa) 
= 
M(\kappa - 1 - \theta) + \psi(\theta) 
\ge 0.
\end{equation*}
For every integer $\theta \in \mathbb{Z}_+$ 
such that $\kappa \le \theta < F$, 
$\Phi(\theta) - M(W - \kappa) < 0$. 
These imply that  
\begin{equation*}
\sum_{\theta \in [\Theta]_0}(\Phi(\theta)
- M(W - \kappa))
y_2^-(\theta)
\ge 
\sum_{\theta = \kappa}^{F-1}(\Phi(\theta)
- M(W - \kappa)). 
\end{equation*}
Thus, (P4) and \eqref{eq:flow-cost-lower-bound} imply that 
\begin{equation*}
\begin{split}
{\bf Cost}(f) 
& \ge
2MWF
-
\sum_{\theta = 0}^{W-1}\Phi(\theta)
+ 
\sum_{\theta = \kappa}^{F-1}(\Phi(\theta)
- M(W - \kappa))\\
& =
2MWF
-
\sum_{\theta = 0}^{W-1}\Phi(\theta)
+ 
\sum_{\theta = \kappa}^{F-1}\Phi(\theta)
- MW(W - \kappa)\\
& =
2MWF
-
\sum_{\theta = 0}^{W-1}
\psi(\theta)
+ 
\sum_{\theta = \kappa}^{F-1}
\psi(\theta)
- MW\kappa 
- MW(W - \kappa) \\
& =
2MWF
+ 
T
- MW^2
=
MW(2F - W) + T = \Gamma + T. 
\end{split} 
\end{equation*}

Next, 
we prove that 
there exists an element $f \in {\cal F}$ such that 
${\bf Cost}(f) = \Gamma + T$. 
In other words,  
we construct an element in ${\cal F}$ attaining the lower bound.
Define the function $f_{\zeta} \colon A \times [\Theta]_0 \to \mathbb{Z}_+$ 
as follows. 
For each integer $\theta \in [\Theta]_0$, 
we define 
$f_{\zeta}((s^+,v_1), \theta) \coloneqq {\bf 1}_{\{\theta < W\}}$.
For each integer $\theta \in [\Theta]_0$, 
we define 
\begin{equation*}
f_{\zeta}((v_1,v_4),\theta) \coloneqq 
\begin{cases}
{\bf 1}_{\{\zeta(\theta) \in \{-1,1\}\}}
& \mbox{if $\theta \in [W-1]_0$}\\
0
& \mbox{otherwise}.
\end{cases}
\end{equation*}
For each integer $\theta \in [\Theta]_0$ and each 
integer $i \in \{-1,0,1,2\}$, 
we define 
\begin{equation*}
f_{\zeta}(a_i,\theta) \coloneqq 
\begin{cases}
{\bf 1}_{\{\zeta(\theta) = i\}}
& \mbox{if $\theta \in [W-1]_0$}\\
0
& \mbox{otherwise}.
\end{cases}
\end{equation*}
For each integer $\theta \in [\Theta]_0$, 
we define 
\begin{equation*}
f_{\zeta}((v_3,v_2),\theta)
\coloneqq 
\sum_{z \in {\cal D}}
{\bf 1}_{\{z + \Delta_{\zeta(z)} = \theta\}} \cdot {\bf 1}_{\{\zeta(z)\in\{1,2\}\}}. 
\end{equation*}
For each integer $\theta \in [\Theta]_0$, 
we define 
$f_{\zeta}((s^+,v_2),\theta) \coloneqq {\bf 1}_{\{\theta < \kappa\}}$ and 
$f_{\zeta}((v_2,s^-),\theta) \coloneqq 1$. 
Since $\zeta$ is a canonical schedule, 
$z + \Delta_{\zeta(z)} \neq z^{\prime} + \Delta_{\zeta(z^{\prime})}$
for every pair of distinct integers $z,z^{\prime} \in {\cal D}$.  
Thus, 
$f_{\zeta}((v_3,v_2),\theta) \le 1$ for every integer $\theta \in [\Theta]_0$.
For every arc $a \in A \setminus \{(v_3,v_2)\}$, 
(D1) is clearly satisfied. 
The definition of $f_{\zeta}$ implies that 
$\partial f_{\zeta}(v_i,\theta) = 0$ for every integer $i \in \{1,3,4\}$ and 
every integer $\theta \in [\Theta]_0$. 
Furthermore, since $\zeta$ is a canonical schedule, 
$\partial f_{\zeta}(v_2,\theta) = 0$ for every integer $\theta \in [\Theta]_0$.
Finally, since $W + \kappa = F$, 
(D4) is satisfied. 
Thus, 
$f_{\zeta}$ is a feasible dynamic flow in $D$.

Finally, we prove that 
${\bf Cost}(f_{\zeta}) = \Gamma + T$. 
Notice that \eqref{eq:canonical-arrival-bijection} implies that 
\begin{equation*}
\sum_{z \in {\cal D}}\Delta_{\zeta(z)} = 
\sum_{z \in {\cal D}}((z+\Delta_{\zeta(z)}) -z)
= 
\sum_{z \in {\cal A}}z - 
\sum_{z \in {\cal D}}z = W\kappa. 
\end{equation*}
Furthermore, \eqref{eq:canonical-arrival-bijection}, (P3), and (P4) imply that
\begin{equation*}
\sum_{z \in {\cal D}}\omega_{\zeta(z)} = 
\sum_{z \in {\cal D}}(\psi(z+\Delta_{\zeta(z)}) - \psi(z))
= 
\psi({\cal A}) - \psi({\cal D}) = T. 
\end{equation*}
Thus, 
\begin{equation*}
\sum_{z \in {\cal D}}c_{\zeta(z)} = 
\sum_{z \in {\cal D}}(M(F - \Delta_{\zeta(z)}) + \omega_{\zeta(z)}) 
= MWF - MW\kappa + T = MW^2 + T. 
\end{equation*}
By adding the cost for the arc $(s^+,v_2)$, we have 
\begin{equation*}
{\bf Cost}(f_{\zeta}) 
= MW^2 + T + \kappa \cdot 2MW
= MW(2F - W) + T = \Gamma + T. 
\end{equation*}
This completes the proof. 

\subsection{Proof of Lemma~\ref{lem:canonical-schedule-and-potential}}
\label{sec:canonical-schedule-potential-proof}

In order to prove 
Lemma~\ref{lem:canonical-schedule-and-potential}, we 
first prove the following property of the function $\beta$.

\begin{lemma} \label{lem:height-half-period-antisymmetry}
For every integer $i \in [M-1]_0$, 
$\beta(i + (M/2)) = - \beta(i)$.
\end{lemma}
\begin{proof}
First, we prove the following claims. 
\begin{claim} \label{clm:half-period-permutation}
$\{(i + (M/2)) \bmod M \mid i \in [M-1]_0\} = [M-1]_0$. 
\end{claim}
\begin{proof}
Define the function ${\sf sh} \colon [M-1]_0 \to [M-1]_0$ 
by 
\begin{equation*}
{\sf sh}(i) \coloneqq (i + (M/2)) \bmod M.
\end{equation*} 
Then since ${\sf sh}({\sf sh}(i)) = i$ for every integer $i \in [M-1]_0$,
${\sf sh}(i) \neq {\sf sh}(j)$ holds for every pair of distinct 
integers $i,j \in [M-1]_0$.
This completes the proof. 
\end{proof}
\begin{claim} \label{clm:half-period-constant-sum}
There exists an integer ${\sf cons}$ in $\mathbb{Z}$ 
such that 
\begin{equation*}
\forall i \in [M-1]_0 \colon 
\beta(i + (M/2)) + \beta(i) = {\sf cons}.
\end{equation*}
\end{claim}
\begin{proof}
Since $M$ is even, 
Lemma~\ref{lem:rotation-coprimality} implies that $d$ is odd. 
Thus, 
for every integer $i \in [M-1]_0$, 
\begin{equation*}
d(i + (M/2)) \equiv di + M/2 \pmod M.
\end{equation*}
This implies that, 
for every integer $i \in [M-1]_0$, 
\begin{equation*}
\xi(i + (M/2))
\equiv
d(i + (M/2)) 
\equiv
di + (M/2) 
\equiv
\xi(i) + (M/2) 
\pmod M.
\end{equation*}
Thus, for every integer $i \in [M-2]_0$, 
\begin{equation*}
\begin{split}
& (\beta(i + 1 + (M/2)) + \beta(i + 1)) - 
(\beta(i + (M/2)) + \beta(i)) \\
& = (\beta(i + 1 + (M/2))  - \beta(i + (M/2))) 
+ (\beta(i + 1) - \beta(i)) \\
& = - (\beta(i + 1) - \beta(i))
+ (\beta(i + 1) - \beta(i)) = 0,
\end{split}
\end{equation*} 
where the second equality follows from the definition of 
$\beta(i + 1) - \beta(i)$.
\end{proof}
\begin{claim} \label{clm:height-extreme-values}
$\min_{i \in [M-1]_0}\beta(i) = -\alpha([\sigma])/2$ and 
$\max_{i \in [M-1]_0}\beta(i) = \alpha([\sigma])/2$. 
\end{claim}
\begin{proof}
Lemma~\ref{lem:balanced-height-subset} implies that, 
for every integer $i \in I_{(1,1,\dots,1)}$,
$\beta(i) = \alpha([\sigma])/2$. 
Furthermore, for every integer $i \in I_{(-1,-1,\dots,-1)}$,
$\beta(i) = - \alpha([\sigma])/2$. 
Thus, 
this claim follows from
Lemma~\ref{lem:height-uniform-bound}. 
\end{proof}

We are now ready to prove this lemma. 
Claim~\ref{clm:half-period-constant-sum} implies that 
\begin{equation*}
\max_{i \in [M-1]_0}\beta(i + (M/2)) 
= \max_{i \in [M-1]_0}({\sf cons} - \beta(i))
= {\sf cons} - \min_{i \in [M-1]_0}\beta(i). 
\end{equation*}
Thus, since Claim~\ref{clm:half-period-permutation} implies that
\begin{equation*}
\max_{i \in [M-1]_0}\beta(i + (M/2)) 
=
\max_{i \in [M-1]_0}\beta(i), 
\end{equation*} 
we have
\begin{equation*}
\max_{i \in [M-1]_0}\beta(i) 
= {\sf cons} - \min_{i \in [M-1]_0}\beta(i). 
\end{equation*}
This and Claim~\ref{clm:height-extreme-values}
imply ${\sf cons} = 0$. 
This completes the proof.
\end{proof} 

From here, we prove Lemma~\ref{lem:canonical-schedule-and-potential}. 

\begin{claim} \label{clm:zero-height-index}
There exists an integer $i^{\ast} \in [M-1]_0$
such that $\beta(i^{\ast}) = 0$. 
\end{claim}
\begin{proof}
If $\beta(i) = 0$ for every integer $i \in [M-1]_0$, 
then this claim clearly holds. 
Thus, we assume that there exists an integer $j \in [M-1]_0$ such that 
$\beta(j) \neq 0$. 
Lemma~\ref{lem:height-half-period-antisymmetry} implies that 
$\beta(j)$ and $\beta(j + (M/2))$ have opposite signs. 
Furthermore, since $\alpha([\sigma])$ is even, 
$\beta(0) \in \mathbb{Z}$.
Thus, since 
$|\beta(i+1) - \beta(i)| \le 1$ for every integer $i \in \mathbb{Z}_+$, 
$\beta(\cdot)$ attains zero when its sign changes, i.e., 
there exists an integer $j^{\ast} \in \mathbb{Z}_+$
such that $\beta(j^{\ast}) = 0$.
If we define $i^{\ast} \coloneqq j^{\ast} \bmod M$,
then $\beta(i^{\ast}) = 0$. This completes the proof. 
\end{proof}

Define the function $\beta^{\ast} \colon \mathbb{Z}_+ \to \mathbb{Z}$
by $\beta^{\ast}(i) \coloneqq \beta(i^{\ast} + i)$.
Then $\beta^{\ast}(0) = \beta(i^{\ast}) = 0$.
Lemma~\ref{lem:height-periodicity} implies that 
$\beta^{\ast}(M) = \beta^{\ast}(0) = 0$. 
For each integer $i \in \mathbb{Z}_+$,
$\partial \beta^{\ast}(i) 
\coloneqq \beta^{\ast}(i+1) - \beta^{\ast}(i)$.

Define ${\bf P}$ as the set of integers $i \in [M-1]_0$ such that 
$\beta^{\ast}(i) \neq 0$.
A subset ${\bf B} \subseteq {\bf P}$ is called 
a \emph{block} if 
there exist integers $j_1,j_2 \in [M-1]_0$
such that $j_1 < j_2$, ${\bf B} = [j_2] \setminus [j_1]$, 
$\beta^{\ast}(j_1) = 0$, and 
$\beta^{\ast}(j_2+1) = 0$. 
In other words, a block is a maximal consecutive interval of ${\bf P}$. 
Then ${\bf P}$ can be uniquely partitioned into 
blocks ${\bf B}_1,{\bf B}_2,\dots, {\bf B}_h$. 
For each integer $k \in [h]$,
we define $\ell_k \coloneqq |{\bf B}_k|$. 
Since $|\partial\beta^{\ast}(i)| \le 1$
for every integer $i \in \mathbb{Z}_+$, 
the values in $\{\beta^{\ast}(i) \mid i \in {\bf B}_k\}$ 
have the same sign  
for each integer $k \in [h]$. 
For each integer $k \in [h]$, 
if the values in $\{\beta^{\ast}(i) \mid i \in {\bf B}_k\}$ 
are positive (resp.\ 
negative), then we call ${\bf B}_k$ a \emph{positive 
block} (resp.\ \emph{negative block}). 

For each integer $k \in [h]$ and each integer $i \in [\ell_k]_0$, 
we define 
\begin{equation*}
\mu_k(i) \coloneqq
\begin{cases}
i^{\ast} + \min {\bf B}_k - 1 + i \pmod M & \mbox{if ${\bf B}_k$ is a positive block}\\
i^{\ast} + \max {\bf B}_k - i \pmod M & \mbox{otherwise}.
\end{cases}
\end{equation*}
For each integer $k \in [h]$ and each integer $i \in [\ell_k-1]_0$, 
we define 
\begin{equation*}
\rho_k(i) \coloneqq
\begin{cases}
\beta^{\ast}(\min {\bf B}_k + i) & \mbox{if ${\bf B}_k$ is a positive block}\\
- \beta^{\ast}(\max {\bf B}_k - i) & \mbox{otherwise}.
\end{cases}
\end{equation*}
Furthermore, 
for each integer $k \in [h]$, 
we define $\rho_k(-1) \coloneqq 0$ and 
$\rho_k(\ell_k) \coloneqq 0$. 

For every integer $k \in [h]$ and every integer $i \in [\ell_k-1]_0$, 
since $\min {\bf B}_k + i, \max {\bf B}_k - i \in {\bf B}_k$, 
we have $\rho_k(i) > 0$.
Furthermore, the following facts hold.

\begin{claim} \label{clm:block-height-increments}
For every integer $k \in [h]$ and every integer $i \in [\ell_k]_0$, 
\begin{equation*}
\rho_k(i) - \rho_k(i-1) = \beta(\mu_k(i)+1) - \beta(\mu_k(i)).
\end{equation*} 
\end{claim}
\begin{proof}
Let $k$ be an integer in $[h]$. 

Assume that ${\bf B}_k$ is a positive block. 
For every integer $i \in [\ell_k - 1]$, 
\begin{equation*}
\begin{split}
& 
\rho_k(i) - \rho_k(i-1) =
\beta^{\ast}(\min {\bf B}_k + i) - \beta^{\ast}(\min {\bf B}_k + i - 1)\\
& =
\beta(i^{\ast} + \min {\bf B}_k + i) 
- \beta(i^{\ast} + \min {\bf B}_k + 
i - 1) 
= \beta(\mu_k(i)+1) - \beta(\mu_k(i)).
\end{split}
\end{equation*}
Next, we consider the case where $i = \ell_k$. 
Since $\min {\bf B}_k + \ell_k = \max {\bf B}_k + 1$, we have 
\begin{equation*}
\begin{split}
\rho_k(\ell_k) - \rho_k(\ell_k-1) & = 
- \beta^{\ast}(\min {\bf B}_k + \ell_k - 1) \\ 
& 
= 
\beta^{\ast}(\min {\bf B}_k + \ell_k)  
- \beta^{\ast}(\min {\bf B}_k + \ell_k - 1) \\ 
& = \beta(\mu_k(\ell_k)+1) - \beta(\mu_k(\ell_k)).
\end{split} 
\end{equation*}
Finally, we consider the case where $i = 0$. 
In this case, 
we have 
\begin{equation*}
\begin{split}
\rho_k(0) - \rho_k(-1) & = 
\beta^{\ast}(\min {\bf B}_k) 
= 
\beta^{\ast}(\min {\bf B}_k) 
- \beta^{\ast}(\min {\bf B}_k - 1) \\ 
& = \beta(\mu_k(0)+1) - \beta(\mu_k(0)).
\end{split} 
\end{equation*}
This completes the proof of this case. 

Assume that ${\bf B}_k$ is a negative block. 
For every integer $i \in [\ell_k - 1]$, 
\begin{equation*}
\begin{split}
& 
\rho_k(i) - \rho_k(i-1) =
- \beta^{\ast}(\max {\bf B}_k - i) 
+ \beta^{\ast}(\max {\bf B}_k - i + 1)\\
& =
\beta(i^{\ast} + \max {\bf B}_k - i + 1) 
- \beta(i^{\ast} + \max {\bf B}_k 
- i) 
= \beta(\mu_k(i)+1) - \beta(\mu_k(i)).
\end{split}
\end{equation*}
Next, we consider the case where $i = \ell_k$. 
Since $\max {\bf B}_k - \ell_k = \min {\bf B}_k - 1$, 
we have 
\begin{equation*}
\begin{split}
\rho_k(\ell_k) - \rho_k(\ell_k-1) & = 
\beta^{\ast}(\max {\bf B}_k - \ell_k + 1) \\ 
& 
= 
\beta^{\ast}(\max {\bf B}_k - \ell_k + 1)
-
\beta^{\ast}(\max {\bf B}_k - \ell_k)\\
& = \beta(\mu_k(\ell_k)+1) - \beta(\mu_k(\ell_k)).
\end{split} 
\end{equation*}
Finally, we consider the case where $i = 0$. 
In this case, 
we have 
\begin{equation*}
\begin{split}
\rho_k(0) - \rho_k(-1) & = 
- \beta^{\ast}(\max {\bf B}_k) 
= 
\beta^{\ast}(\max {\bf B}_k + 1) 
- \beta^{\ast}(\max {\bf B}_k) \\ 
& = \beta(\mu_k(0)+1) - \beta(\mu_k(0)).
\end{split} 
\end{equation*}
This completes the proof. 
\end{proof} 

\begin{claim} \label{clm:disjoint-block-index-sets}
For every pair of distinct integers $k,k^{\prime} \in [h]$, 
\begin{equation*}
\{\mu_k(i) \mid i \in [\ell_k]_0\} \cap 
\{\mu_{k^{\prime}}(i) \mid i \in [\ell_{k^{\prime}}]_0\} = \emptyset.
\end{equation*}
\end{claim}
\begin{proof}
Let $k,k^{\prime}$ be distinct integers in $[h]$. 
Assume that $\max {\bf B}_k < \min {\bf B}_{k^{\prime}}$. 
Define 
\begin{equation*}
{\bf B}_k^+ \coloneqq {\bf B}_k \cup \{\min{\bf B}_k-1\}, \ \ \  
{\bf B}_{k^{\prime}}^+ \coloneqq {\bf B}_{k^{\prime}} \cup \{\min{\bf B}_{k^{\prime}}-1\}.  
\end{equation*}
Then since $\beta^{\ast}(\min{\bf B}_{k^{\prime}}-1) = 0$ and 
$\beta^{\ast}(\max{\bf B}_k) \neq 0$,
we have ${\bf B}_k^+ \cap {\bf B}_{k^{\prime}}^+ = \emptyset$.  
This implies that  
since 
$(i^{\ast} + i) \bmod M \neq  
(i^{\ast} + j) \bmod M$ for every pair of distinct integers
$i,j \in [M-1]_0$, 
\begin{equation*}
\{(i^{\ast} + i) \bmod M \mid i \in {\bf B}_k^+\}
\cap 
\{(i^{\ast} + i) \bmod M \mid i \in {\bf B}_{k^{\prime}}^+\} =
\emptyset. 
\end{equation*} 
This is the desired equation in this claim. 
This completes the proof. 
\end{proof} 

For every integer $k \in [h]$ and each integer $i \in [\ell_k]_0$, 
we define 
\begin{equation*}
\Sigma_k^+(i) 
\coloneqq
\sum_{j \in [i]_0}
{\bf 1}_{\{\xi(\mu_k(j)) < \kappa\}}, \ \ \ 
\Sigma_k^-(i) 
\coloneqq
\sum_{j \in [i]_0}
{\bf 1}_{\{M/2 \le \xi(\mu_k(j)) < (M/2) + \kappa\}}. 
\end{equation*}
Then Claim~\ref{clm:block-height-increments} implies that, 
for every integer $k \in [h]$ and every integer $i \in [\ell_k]_0$, 
\begin{equation} \label{eq:matching-prefix-balance}
\begin{split}
\Sigma_k^+(i) - \Sigma_k^-(i) 
& = \sum_{j \in [i]_0}({\bf 1}_{\{\xi(\mu_k(j)) < \kappa\}}
- {\bf 1}_{\{M/2 \le \xi(\mu_k(j)) < (M/2) + \kappa\}}) \\
& = \sum_{j \in [i]_0}(\beta(\mu_k(j) + 1) - \beta(\mu_k(j))) \\
& = \sum_{j \in [i]_0}(\rho_k(j) - \rho_k(j-1)) 
= \rho_k(i) \ge 0.  
\end{split}
\end{equation}

Notice that, for every integer $k \in [h]$,
since 
$\rho_k(\ell_k) = 0$,
\eqref{eq:matching-prefix-balance} implies 
that $\Sigma_k^+(\ell_k) = \Sigma_k^-(\ell_k)$.
Thus, for every integer $k \in [h]$, we define 
$\Sigma_k \coloneqq \Sigma_k^+(\ell_k) = \Sigma_k^-(\ell_k)$. 
Let $o^+_{k,1} < o^+_{k,2} < \dots < o^+_{k,\Sigma_k}$
denote the integers 
$j \in [\ell_k]_0$ such that 
$\xi(\mu_k(j)) < \kappa$. 
Let $o^-_{k,1} < o^-_{k,2} < \dots < o^-_{k,\Sigma_k}$
denote 
the integers 
$j \in [\ell_k]_0$ such that
$M/2 \le \xi(\mu_k(j)) < (M/2) + \kappa$.
We consider 
the set of 
ordered pairs 
\begin{equation*}
\{(o^+_{k,i},o^-_{k,i}) \in [\ell_k]_0 \times [\ell_k]_0 
\mid i \in [\Sigma_k]\}.
\end{equation*}
Then 
\eqref{eq:matching-prefix-balance} implies 
that 
$o^+_{k,i} < o^-_{k,i}$ for every integer $i \in [\Sigma_k]$. 

For each integer $k \in [h]$ and 
each integer $i \in [\Sigma_k]$, 
we define 
${\bf o}_{k,i} \coloneqq o^-_{k,i} - o^+_{k,i}$. 
Then  
\eqref{eq:matching-prefix-balance} implies that 
\begin{equation*}
\begin{split}
\sum_{i \in [\Sigma_k]}{\bf o}_{k,i}
& = 
\sum_{i \in [\Sigma_k]}|\{j \in [\ell_k-1]_0 \mid 
o^+_{k,i} \le j < o^-_{k,i}\}|\\
& = 
\sum_{j \in [\ell_k-1]_0}|\{i \in [\Sigma_k] \mid 
o^+_{k,i} \le j < o^-_{k,i}\}|\\
& 
= 
\sum_{j \in [\ell_k-1]_0}(\Sigma_k^+(j) - \Sigma_k^-(j))
= 
\sum_{j \in [\ell_k-1]_0}\rho_k(j)
= 
\sum_{j \in {\bf B}_k}|\beta^{\ast}(j)|. 
\end{split}
\end{equation*}
Thus, since $\beta^{\ast}(i) = 0$ for every 
integer $i \in [M-1]_0 \setminus {\bf P}$, 
Lemma~\ref{lem:height-periodicity} implies that 
\begin{equation} \label{eq:moving-steps-total-height}
\begin{split}
\sum_{k \in [h]}\sum_{i \in [\Sigma_k]}{\bf o}_{k,i}
& = 
\sum_{k \in [h]}\sum_{i \in {\bf B}_k}|\beta^{\ast}(i)| 
= 
\sum_{i \in {\bf P}}|\beta^{\ast}(i)|\\
& 
= 
\sum_{i \in [M-1]_0}|\beta^{\ast}(i)| 
= 
\sum_{i = i^{\ast}}^{i^{\ast} + M-1}|\beta(i)| 
= 
\sum_{i \in [M-1]_0}|\beta(i)| 
= T. 
\end{split}
\end{equation}

From here, we explicitly construct a canonical schedule. 
For each integer $k \in [h]$, we 
define the integer $\pi_k \in \{-1,1\}$ by 
\begin{equation*}
\pi_k 
\coloneqq
\begin{cases}
1 & \mbox{if ${\bf B}_k$ is a positive block} \\
-1 & \mbox{if ${\bf B}_k$ is a negative block}.
\end{cases}
\end{equation*}

\begin{claim} \label{clm:moving-times-residue}
For each integer $k \in [h]$,
each integer $i \in [\Sigma_k]$, and 
each integer $j \in [{\bf o}_{k,i}]_0$, 
\begin{equation*}
\xi(\mu_k(o^+_{k,i})) + j \cdot \Delta_{\pi_k} 
\equiv \xi(\mu_k(o^+_{k,i}+j)) \pmod M.
\end{equation*} 
\end{claim}
\begin{proof}
Notice that 
\begin{equation*}
\xi(\mu_k(o^+_{k,i})) + j \cdot \Delta_{\pi_k}
\equiv 
(\mu_k(o^+_{k,i}) + j \cdot \pi_k) d
\equiv 
\mu_k(o^+_{k,i} + j) d
\equiv
\xi(\mu_k(o^+_{k,i}+j)) \pmod M. 
\end{equation*}
This completes the proof. 
\end{proof} 

\begin{claim} \label{clm:moving-times-within-horizon}
Let $k$, $i$, and $j$ 
be integers in $[h]$, $[\Sigma_k]$, and 
$[{\bf o}_{k,i}]_0$, respectively. 
Then 
\begin{equation*}
\xi(\mu_k(o^+_{k,i})) + j \cdot \Delta_{\pi_k} < 2M^2 < W.
\end{equation*} 
\end{claim}
\begin{proof}
Let $k$, $i$, and $j$ be integers in $[h]$, $[\Sigma_k]$, and 
$[{\bf o}_{k,i}]_0$, respectively. 
The definition of $o^+_{k,i}$ 
implies that 
$\xi(\mu_k(o^+_{k,i})) < \kappa$. 
Thus, since ${\bf o}_{k,i} \le \ell_k \le M-1$, we have 
\begin{equation*}
\xi(\mu_k(o^+_{k,i})) + j \cdot \Delta_{\pi_k} 
< \kappa + (M-1)(M + d)
< (M/2) + (M-1)(M + (M/2)) \le 2M^2. 
\end{equation*}
This completes the proof. 
\end{proof}

For each integer $k \in [h]$
and each integer $i \in [\Sigma_k]$,
we define
\begin{equation*}
R_{k,i} \coloneqq
\frac{2M^2 + \xi(\mu_k(o^-_{k,i})) - \xi(\mu_k(o^+_{k,i})) -  
{\bf o}_{k,i} \cdot \Delta_{\pi_k}}{M}. 
\end{equation*}

\begin{claim} \label{clm:padding-count-integrality}
For every integer $k \in [h]$
and every integer $i \in [\Sigma_k]$,
we have $R_{k,i} \in \mathbb{N}$. 
\end{claim}
\begin{proof}
Let $k$ and $i$ be integers in $[h]$ and 
$[\Sigma_k]$, respectively.
Claim~\ref{clm:moving-times-residue} implies that 
\begin{equation*}
\xi(\mu_k(o^+_{k,i})) +  
{\bf o}_{k,i} \cdot \Delta_{\pi_k}
\equiv 
\xi(\mu_k(o^-_{k,i})) \pmod M.
\end{equation*}
Thus,  
the numerator of $R_{k,i}$ is divisible by $M$. 

Claim~\ref{clm:moving-times-within-horizon} implies that 
\begin{equation*}
2M^2 + \xi(\mu_k(o^-_{k,i})) - \xi(\mu_k(o^+_{k,i})) -  
{\bf o}_{k,i} \cdot \Delta_{\pi_k}
\ge 2M^2 - \xi(\mu_k(o^+_{k,i})) -  
{\bf o}_{k,i} \cdot \Delta_{\pi_k} > 0. 
\end{equation*}
This implies that $R_{k,i} > 0$. 
This completes the proof. 
\end{proof} 

\begin{claim} \label{clm:padding-times-within-horizon}
For each integer $k \in [h]$, 
each integer $i \in [\Sigma_k]$, and 
each integer $j \in [R_{k,i}-1]_0$, 
\begin{equation*}
\xi(\mu_k(o^+_{k,i})) + {\bf o}_{k,i} \cdot \Delta_{\pi_k} + jM \in {\cal D}.
\end{equation*} 
\end{claim}
\begin{proof}
Let $k$, $i$, and 
$j$ be integers in $[h]$, $[\Sigma_k]$, and 
$[R_{k,i}-1]_0$, respectively. 
Then since we have  
$\xi(\mu_k(o^-_{k,i})) \le (M/2) + \kappa$, 
\begin{equation*} 
\begin{split}
& \xi(\mu_k(o^+_{k,i})) + {\bf o}_{k,i} \cdot \Delta_{\pi_k} + jM
\le 
\xi(\mu_k(o^+_{k,i})) + {\bf o}_{k,i} \cdot \Delta_{\pi_k} + (R_{k,i} - 1)M \\
& \ \ \ 
=  
\xi(\mu_k(o^+_{k,i})) + {\bf o}_{k,i} \cdot \Delta_{\pi_k} +  2M^2 + 
\xi(\mu_k(o^-_{k,i})) - \xi(\mu_k(o^+_{k,i})) -  
{\bf o}_{k,i} \cdot \Delta_{\pi_k} 
- M \\
& \ \ \ 
=  
2M^2 - M + \xi(\mu_k(o^-_{k,i})) 
<
2M^2 - M + (M/2) + \kappa
< 
2M^2 - M + (M/2) + M
= W. 
\end{split}
\end{equation*}
This completes the proof. 
\end{proof}

For each integer $k \in [h]$ and 
each integer $i \in [\Sigma_k]$, 
since $\xi(\mu_k(o^-_{k,i})) < M/2 + \kappa$, 
\begin{equation} \label{eq:last-padding-departure-bound}
\xi(\mu_k(o^+_{k,i})) + {\bf o}_{k,i} \cdot \Delta_{\pi_k} + (R_{k,i}-1) \cdot M
= 2M^2 + \xi(\mu_k(o^-_{k,i})) - M
< W + \kappa - M.
\end{equation}
For each integer $k \in [h]$ and 
each integer $i \in [\Sigma_k]$, 
we define 
\begin{equation*}
\begin{split}
{\cal D}_{k,i} 
& \coloneqq 
\{\xi(\mu_k(o^+_{k,i})) + j \cdot \Delta_{\pi_k} 
\mid j \in [{\bf o}_{k,i}-1]_0\}
\subseteq {\cal D}\\
{\cal D}_{k,i}^+ 
& \coloneqq 
\{\xi(\mu_k(o^+_{k,i})) + {\bf o}_{k,i}\cdot \Delta_{\pi_k} + jM 
\mid j \in [R_{k,i}-1]_0\} \subseteq {\cal D}\\
{\cal D}_{k,i}^{++} 
& \coloneqq 
\{\xi(\mu_k(o^+_{k,i})) + {\bf o}_{k,i}\cdot \Delta_{\pi_k} + jM 
\mid j \in [R_{k,i}]_0\}. 
\end{split}
\end{equation*}

\begin{claim} \label{clm:disjoint-moving-times}
For every pair of integers $k,k^{\prime} \in [h]$, 
every integer $i \in [\Sigma_k]$, and 
every integer $i^{\prime} \in [\Sigma_{k^{\prime}}]$, 
if $(k,i) \neq (k^{\prime},i^{\prime})$, then 
we have 
${\cal D}_{k,i} \cap {\cal D}_{k^{\prime},i^{\prime}} 
= \emptyset$. 
\end{claim}
\begin{proof}
Assume that there exist 
a pair of integers $k,k^{\prime} \in [h]$, 
an integer
$i \in [\Sigma_k]$, and 
an integer
$i^{\prime} \in [\Sigma_{k^{\prime}}]$
such that 
$(k,i) \neq (k^{\prime},i^{\prime})$ and 
${\cal D}_{k,i} \cap {\cal D}_{k^{\prime},i^{\prime}} \neq \emptyset$. 
That is,
there exists a pair of integers 
$j \in [{\bf o}_{k,i}-1]_0$ and 
$j^{\prime} \in [{\bf o}_{k^{\prime},i^{\prime}}-1]_0$ such that 
\begin{equation*}
\xi(\mu_k(o^+_{k,i})) + j \cdot \Delta_{\pi_k}
=
\xi(\mu_{k^{\prime}}(o^+_{k^{\prime},i^{\prime}})) + j^{\prime} 
\cdot \Delta_{\pi_{k^{\prime}}}.
\end{equation*}
Then 
since Claim~\ref{clm:moving-times-residue} implies that 
\begin{equation*}
\xi(\mu_k(o^+_{k,i} + j))
= 
\xi(\mu_{k^{\prime}}(o^+_{k^{\prime},i^{\prime}} + j^{\prime})), 
\end{equation*}
Lemma~\ref{lem:rotation-coprimality}
implies that 
$\mu_k(o^+_{k,i} + j)
= 
\mu_{k^{\prime}}(o^+_{k^{\prime},i^{\prime}} + j^{\prime})$.
Thus, Claim~\ref{clm:disjoint-block-index-sets} implies
that $k = k^{\prime}$. 

Since $o^+_{k,i} + j, o^+_{k,i^{\prime}} + j^{\prime} < M$, 
we have 
$o^+_{k,i} + j = o^+_{k,i^{\prime}} + j^{\prime}$. 
Define $z \coloneqq o^+_{k,i} + j$. 
Without loss of generality, we assume that 
$o^+_{k,i} > o^+_{k,i^{\prime}}$. 
Then 
\begin{equation*}
\begin{split}
& 
(\xi(\mu_k(o^+_{k,i^{\prime}})) + j^{\prime} 
\cdot \Delta_{\pi_k})
-
(\xi(\mu_k(o^+_{k,i})) + j 
\cdot \Delta_{\pi_k})\\
& = 
(\xi(\mu_k(o^+_{k,i^{\prime}})) + (z - o^+_{k,i^{\prime}}) 
\cdot \Delta_{\pi_k})
-
(\xi(\mu_k(o^+_{k,i})) + (z - o^+_{k,i}) 
\cdot \Delta_{\pi_k})
\\
& =
(\xi(\mu_k(o^+_{k,i^{\prime}})) - \xi(\mu_k(o^+_{k,i})))
+
(o^+_{k,i} - o^+_{k,i^{\prime}}) \cdot \Delta_{\pi_k}\\
& 
\ge -(\kappa - 1) + \Delta_{\pi_k} 
\ge -(\kappa - 1) + (M - d)
> -(M/2) + 1 + M - (M/2) > 0. 
\end{split}
\end{equation*}
However, this is a contradiction. 
This completes the proof. 
\end{proof} 

\begin{claim} \label{clm:disjoint-moving-padding-times}
For every pair of integers $k,k^{\prime} \in [h]$, 
every integer $i \in [\Sigma_k]$, and 
every integer $i^{\prime} \in [\Sigma_{k^{\prime}}]$, 
if $(k,i) \neq (k^{\prime},i^{\prime})$, then 
we have 
${\cal D}_{k,i} \cap {\cal D}_{k^{\prime},i^{\prime}}^{++} 
= \emptyset$. 
\end{claim}
\begin{proof}
Assume that there exist 
a pair of integers $k,k^{\prime} \in [h]$, 
an integer
$i \in [\Sigma_k]$, and 
an integer
$i^{\prime} \in [\Sigma_{k^{\prime}}]$
such that 
$(k,i) \neq (k^{\prime},i^{\prime})$ and 
${\cal D}_{k,i} \cap {\cal D}^{++}_{k^{\prime},i^{\prime}} \neq \emptyset$. 
That is,
there exists a pair of integers 
$j \in [{\bf o}_{k,i}-1]_0$ and 
$j^{\prime} \in [R_{k^{\prime},i^{\prime}}]_0$ such that 
\begin{equation*}
\xi(\mu_k(o^+_{k,i})) + j \cdot \Delta_{\pi_k}
=
\xi(\mu_{k^{\prime}}(o^+_{k^{\prime},i^{\prime}})) + {\bf o}_{k^{\prime},i^{\prime}} 
\cdot \Delta_{\pi_{k^{\prime}}} + j^{\prime}M.
\end{equation*}
Then Claim~\ref{clm:moving-times-residue} implies that 
\begin{equation*}
\xi(\mu_k(o^+_{k,i} + j))
= 
\xi(\mu_{k^{\prime}}(o^+_{k^{\prime},i^{\prime}} + {\bf o}_{k^{\prime},i^{\prime}}))
=
\xi(\mu_{k^{\prime}}(o^-_{k^{\prime},i^{\prime}})). 
\end{equation*}
This and Lemma~\ref{lem:rotation-coprimality}
imply that 
$\mu_k(o^+_{k,i} + j)
= 
\mu_{k^{\prime}}(o^-_{k^{\prime},i^{\prime}})$.
Thus, Claim~\ref{clm:disjoint-block-index-sets} implies 
that $k = k^{\prime}$. 
Since $o^+_{k,i} + j, o^-_{k,i^{\prime}} < M$, 
$o^+_{k,i} + j = o^-_{k,i^{\prime}}$.
If $i < i^{\prime}$, then 
$o^+_{k,i} + j \le o^-_{k,i} < o^-_{k,i^{\prime}}$. 
However, this is a contradiction. 
Thus, $i > i^{\prime}$.
Then since $o^+_{k,i} > o^+_{k,i^{\prime}}$, 
\begin{equation*}
\begin{split}
& 
(\xi(\mu_k(o^+_{k,i^{\prime}})) + {\bf o}_{k,i^{\prime}} 
\cdot \Delta_{\pi_k})
-
(\xi(\mu_k(o^+_{k,i})) + j 
\cdot \Delta_{\pi_k})\\
& = 
(\xi(\mu_k(o^+_{k,i^{\prime}})) + (o^-_{k,i^{\prime}} - o^+_{k,i^{\prime}}) 
\cdot \Delta_{\pi_k})
-
(\xi(\mu_k(o^+_{k,i})) + (o^-_{k,i^{\prime}} - o^+_{k,i}) 
\cdot \Delta_{\pi_k})
\\
& =
(\xi(\mu_k(o^+_{k,i^{\prime}})) - \xi(\mu_k(o^+_{k,i})))
+
(o^+_{k,i} - o^+_{k,i^{\prime}}) \cdot \Delta_{\pi_k}\\
& 
\ge -(\kappa - 1) + \Delta_{\pi_k} 
\ge -(\kappa - 1) + (M - d)
> -(M/2) + 1 + M - (M/2) > 0. 
\end{split}
\end{equation*}
However, this is a contradiction. 
This completes the proof. 
\end{proof} 

\begin{claim} \label{clm:disjoint-padding-times}
For every pair of integers $k,k^{\prime} \in [h]$, 
every integer $i \in [\Sigma_k]$, and 
every integer $i^{\prime} \in [\Sigma_{k^{\prime}}]$, 
if $(k,i) \neq (k^{\prime},i^{\prime})$, then 
we have 
${\cal D}_{k,i}^{++} \cap {\cal D}_{k^{\prime},i^{\prime}}^{++} 
= \emptyset$. 
\end{claim}
\begin{proof}
Assume that there exist 
a pair of integers $k,k^{\prime} \in [h]$, 
an integer
$i \in [\Sigma_k]$, and 
an integer
$i^{\prime} \in [\Sigma_{k^{\prime}}]$
such that 
$(k,i) \neq (k^{\prime},i^{\prime})$ and 
${\cal D}^{++}_{k,i} \cap {\cal D}^{++}_{k^{\prime},i^{\prime}} \neq \emptyset$. 
That is,
there exists a pair of integers 
$j \in [R_{k,i}]_0$ and 
$j^{\prime} \in [R_{k^{\prime},i^{\prime}}]_0$ such that 
\begin{equation*}
\xi(\mu_k(o^+_{k,i})) + {\bf o}_{k,i} 
\cdot \Delta_{\pi_{k}} + jM
=
\xi(\mu_{k^{\prime}}(o^+_{k^{\prime},i^{\prime}})) + {\bf o}_{k^{\prime},i^{\prime}} 
\cdot \Delta_{\pi_{k^{\prime}}} + j^{\prime}M.
\end{equation*}
Claim~\ref{clm:moving-times-residue} implies that 
$\xi(\mu_k(o^-_{k,i}))
=
\xi(\mu_{k^{\prime}}(o^-_{k^{\prime},i^{\prime}}))$. 
This and Lemma~\ref{lem:rotation-coprimality}
imply that 
$\mu_k(o^-_{k,i})
=
\mu_{k^{\prime}}(o^-_{k^{\prime},i^{\prime}})$.
Thus, Claim~\ref{clm:disjoint-block-index-sets} implies 
that $k = k^{\prime}$. 
However, since $i \neq i^{\prime}$, 
we have $o^-_{k,i} \neq o^-_{k,i^{\prime}}$.
This is a contradiction. 
\end{proof} 

It follows from 
Claims~\ref{clm:disjoint-moving-times}, 
\ref{clm:disjoint-moving-padding-times}, and 
\ref{clm:disjoint-padding-times} 
that, for every pair of integers $k,k^{\prime} \in [h]$, 
every integer $i \in [\Sigma_k]$, and 
every integer $i^{\prime} \in [\Sigma_{k^{\prime}}]$,  
if $(k,i) \neq (k^{\prime},i^{\prime})$, then 
\begin{equation} \label{eq:disjoint-pair-time-sets}
({\cal D}_{k,i} \cup {\cal D}_{k,i}^{++}) \cap 
({\cal D}_{k^{\prime},i^{\prime}} \cup {\cal D}_{k^{\prime},i^{\prime}}^{++}) 
= \emptyset.
\end{equation} 

Define ${\cal U}$
as the set of integers $z \in {\cal D}$ such that 
$z \notin {\cal D}_{k,i} \cup {\cal D}_{k,i}^+$ holds
for every pair of integers $k \in [h]$ and 
$i \in [\Sigma_k]$. 
Then we define the function $\zeta \colon {\cal D} \to \{-1,0,1,2\}$ as follows.
For each integer $k \in [h]$, 
each integer $i \in [\Sigma_k]$, and 
each integer $z \in {\cal D}_{k,i}$, 
we define 
$\zeta(z) \coloneqq \pi_k$.
For each integer $k \in [h]$, 
each integer $i \in [\Sigma_k]$, and 
each integer $z \in {\cal D}_{k,i}^+$, 
we define 
$\zeta(z) \coloneqq 2$.
For each integer $z \in {\cal U}$, 
we define $\zeta(z) \coloneqq 0$. 

In what follows, we prove that $\zeta$ is a canonical schedule. 
For each integer $z \in \mathbb{Z}$, we define ${\bf inv}(z)$
as the unique integer $i \in [M-1]_0$ such that 
$\xi(i) \equiv z \pmod M$. 
Notice that Lemma~\ref{lem:rotation-coprimality} guarantees the uniqueness of $i$.

\begin{claim} \label{clm:unused-times-in-arrival-window}
${\cal U} \subseteq \{\kappa,\kappa + 1, \dots, W-1\} \subseteq {\cal A}$. 
\end{claim}
\begin{proof}
Let $z$ be an integer in $[\kappa-1]_0$. 
In order to prove this claim, 
it is sufficient to prove that 
$z \in {\cal D}_{k,i}$
for some pair of integers 
$k \in [h]$ and 
$i \in [\Sigma_k]$. 
Define $j$ as the 
unique integer in $[M-1]_0$ such that 
$i^{\ast} + j \equiv {\bf inv}(z) \pmod M$. 
Then since $z < \kappa$, 
$\partial\beta^{\ast}(j) = 1$. 

If $\beta^{\ast}(j) \neq 0$, then $j \in {\bf P}$. 
Thus, since $z < \kappa$, 
there exist integers 
$k \in [h]$ and 
$i \in [\Sigma_k]$
such that $\mu_k(o^+_{k,i}) = {\bf inv}(z)$. 
Thus, $z = \xi({\bf inv}(z)) = \xi(\mu_k(o^+_{k,i})) \in {\cal D}_{k,i}$. 

Assume that $\beta^{\ast}(j) = 0$. 
Recall that 
$\partial\beta^{\ast}(j) = 1$.
Thus, 
there exists an integer 
$k \in [h]$ such that 
${\bf B}_k$ is a positive block and 
$j = \min {\bf B}_k - 1$. 
This implies that 
$o^+_{k,1} = 0$ and 
$\mu_k(0) = {\bf inv}(z)$. 
Thus, 
$z = \xi({\bf inv}(z)) = \xi(\mu_k(o^+_{k,1})) \in {\cal D}_{k,1}$.
This completes the proof. 
\end{proof} 

\begin{claim} \label{clm:assigned-arrivals-in-window}
For every integer $z \in {\cal D}$, 
$z + \Delta_{\zeta(z)} \in {\cal A}$.
\end{claim}
\begin{proof}
Let $z$ be an integer in ${\cal D}$.
If $\zeta(z) = 0$, then 
$z \in {\cal U}$ and 
it follows from Claim~\ref{clm:unused-times-in-arrival-window}
that
we have  
$z + \Delta_{\zeta(z)} = z \in {\cal A}$.
If $\zeta(z) \in \{-1,1\}$, then 
Claim~\ref{clm:moving-times-within-horizon}
implies that 
\begin{equation*}
\kappa < M/2 < z + (M-d) \le z +  \Delta_{\zeta(z)}
< 2M^2
< W + \kappa. 
\end{equation*}
If $\zeta(z) = 2$, then  
$\kappa < M/2 < z +  \Delta_{\zeta(z)} 
< W + \kappa$,
where the third inequality follows from 
\eqref{eq:last-padding-departure-bound}. 
This completes the proof. 
\end{proof} 

The definitions of 
${\cal D}_{k,i}$, 
${\cal D}_{k,i}^+$, and 
${\cal D}_{k,i}^{++}$ imply that 
\begin{equation} \label{eq:pair-arrival-containment}
\forall k \in [h], 
\forall i \in [\Sigma_k] \colon
\{z + \Delta_{\zeta(z)} \mid 
z \in {\cal D}_{k,i} \cup {\cal D}_{k,i}^+\}
\subseteq 
({\cal D}_{k,i} \cup {\cal D}_{k,i}^{++}). 
\end{equation}

\begin{claim} \label{clm:nontrivial-arrivals-avoid-unused-times}
$\{z + \Delta_{\zeta(z)} \mid z \in {\cal D} \setminus {\cal U}\}
\subseteq {\cal A} \setminus {\cal U}$. 
\end{claim}
\begin{proof}
Let $z$ be an integer in ${\cal D} \setminus {\cal U}$.
Then Claim~\ref{clm:assigned-arrivals-in-window}
implies that 
it is sufficient to prove that 
$z + \Delta_{\zeta(z)} \notin {\cal U}$. 
Since $z \notin {\cal U}$, 
$z \in {\cal D}_{k,i} \cup {\cal D}_{k,i}^+$ for some 
integers $k \in [h]$ and 
$i \in [\Sigma_k]$. 

Assume that 
$z + \Delta_{\zeta(z)} \in {\cal D}_{k,i} \cup {\cal D}_{k,i}^+$. 
Then the definition of ${\cal U}$ 
implies that 
$z + \Delta_{\zeta(z)} \notin {\cal U}$. 

Assume that 
$z + \Delta_{\zeta(z)} \notin {\cal D}_{k,i} \cup {\cal D}_{k,i}^+$. 
Then \eqref{eq:pair-arrival-containment}
implies that 
\begin{equation*}
z + \Delta_{\zeta(z)} 
= 
\xi(\mu_k(o^+_{k,i})) + {\bf o}_{k,i} \cdot \Delta_{\pi_k} + R_{k,i} \cdot M
\ge 
2M^2 + \xi(\mu_k(o^-_{k,i}))
\ge W. 
\end{equation*}
This implies that $z + \Delta_{\zeta(z)} \notin {\cal D}$. 
Thus, $z + \Delta_{\zeta(z)} \notin {\cal U}$. 
This completes the proof.  
\end{proof} 

\begin{claim} \label{clm:distinct-nontrivial-arrivals}
For every pair of distinct integers $z,z^{\prime} \in {\cal D} \setminus {\cal U}$, 
$z + \Delta_{\zeta(z)} \neq z^{\prime} + \Delta_{\zeta(z^{\prime})}$. 
\end{claim}
\begin{proof}
Let $z,z^{\prime}$ be distinct integers in ${\cal D} \setminus {\cal U}$.
Assume that 
$z \in {\cal D}_{k,i} \cup {\cal D}_{k,i}^+$ and 
$z^{\prime} \in {\cal D}_{k^{\prime},i^{\prime}} \cup {\cal D}_{k^{\prime},i^{\prime}}^+$ 
for some integers 
$k,k^{\prime} \in [h]$, 
$i \in [\Sigma_k]$, and 
$i^{\prime} \in [\Sigma_{k^{\prime}}]$. 
If $(k,i) \neq (k^{\prime},i^{\prime})$, then  
\eqref{eq:disjoint-pair-time-sets}
and 
\eqref{eq:pair-arrival-containment} 
imply
that 
$z + \Delta_{\zeta(z)} \neq z^{\prime} + \Delta_{\zeta(z^{\prime})}$.
Assume that $(k,i) = (k^{\prime},i^{\prime})$ and 
$z < z^{\prime}$.
The definitions of 
${\cal D}_{k,i}$ and 
${\cal D}_{k,i}^{++}$ imply that 
$z + \Delta_{\zeta(z)} \le z^{\prime}$.
Thus, since $\Delta_{\zeta(z^{\prime})} > 0$,
$z + \Delta_{\zeta(z)} \neq z^{\prime} + \Delta_{\zeta(z^{\prime})}$.
\end{proof}

\begin{claim} \label{clm:canonical-schedule-bijection}
$\zeta$ is a canonical schedule. 
\end{claim}
\begin{proof}
Claim~\ref{clm:unused-times-in-arrival-window}
implies that 
$|{\cal D} \setminus {\cal U}| = |{\cal A} \setminus {\cal U}|$. 
Thus, Claims~\ref{clm:nontrivial-arrivals-avoid-unused-times} and 
\ref{clm:distinct-nontrivial-arrivals}
imply that 
\begin{equation*}
\{z + \Delta_{\zeta(z)} \mid z \in {\cal D} \setminus {\cal U}\}
= {\cal A} \setminus {\cal U}.
\end{equation*}
Since $\{z + \Delta_{\zeta(z)} \mid z \in {\cal U}\} = {\cal U}$, 
this completes the proof.
\end{proof} 

What remains is to 
construct a potential function $\psi \colon \mathbb{Z} \to \mathbb{Z}$
satisfying (P1), (P2), (P3), and (P4).
For each integer $i \in \mathbb{Z} \setminus \{0\}$, we define 
${\rm sgn}(i)$ by
\begin{equation*}
{\rm sgn}(i) \coloneqq 
\begin{cases}
1 & \mbox{if $i > 0$}\\
-1 & \mbox{if $i < 0$}.
\end{cases}
\end{equation*}
Furthermore, we define ${\rm sgn}(0) \coloneqq 0$.
Define 
$S_0 \coloneqq 0$.
For each integer $i \in [M-1]$, we define 
\begin{equation*}
S_i \coloneqq \sum_{j \in [i]}{\rm sgn}(\beta(j)).
\end{equation*}
Define  
$S^{\ast} \coloneqq \min_{i \in [M-1]_0}S_i$. 
Define the function $\psi \colon \mathbb{Z} \to \mathbb{Z}$ by 
$\psi(z) \coloneqq S_{{\bf inv}(z)} - S^{\ast}$. 
For every integer $z \in \mathbb{Z}$, 
since ${\bf inv}(z) = {\bf inv}(z+M)$, 
$\psi(z) = \psi(z + M)$. 

From here, we prove that 
$\psi$ satisfies (P1), (P2), (P3), and (P4).
To this end, 
we first prove the following claim.

\begin{claim} \label{clm:cyclic-potential-increments}
For every integer $i \in [M-1]$, 
$\psi(\xi(i)) - \psi(\xi(i-1)) = {\rm sgn}(\beta(i))$. 
Furthermore, $\psi(\xi(0)) - \psi(\xi(M-1)) = {\rm sgn}(\beta(0))$. 
\end{claim}
\begin{proof}
For every integer $i \in [M-1]$, the equation 
follows from the definition of $\psi$. 

Lemma~\ref{lem:height-half-period-antisymmetry} implies that 
\begin{equation*}
\begin{split}
S_{M-1} 
& = \sum_{i = 1}^{M-1} {\rm sgn}(\beta(i)) 
= 
\sum_{i = 0}^{M/2-1} {\rm sgn}(\beta(i)) 
+
\sum_{i = M/2}^{M-1} {\rm sgn}(\beta(i))
- {\rm sgn}(\beta(0))\\
& 
= 
\sum_{i = 0}^{M/2-1} {\rm sgn}(\beta(i)) 
+
\sum_{i = 0}^{M/2-1} {\rm sgn}(\beta(i + (M/2)) )
- {\rm sgn}(\beta(0))\\
& = 
\sum_{i = 0}^{M/2-1} {\rm sgn}(\beta(i)) 
- 
\sum_{i = 0}^{M/2-1} {\rm sgn}(\beta(i)) 
- {\rm sgn}(\beta(0)) 
= - {\rm sgn}(\beta(0)).
\end{split} 
\end{equation*}
Thus, 
\begin{equation*}
\psi(\xi(0)) - \psi(\xi(M-1)) = S_0 - S_{M-1} = {\rm sgn}(\beta(0)). 
\end{equation*}
This completes the proof. 
\end{proof} 

{\bf (P1)} 
Let $i,i^{\prime}$ be integers in $[M-1]_0$ such that $i < i^{\prime}$.
Then 
\begin{equation*}
S_{i^{\prime}} - S_i = 
\sum_{j=1}^{i^{\prime}}{\rm sgn}(\beta(j))
-
\sum_{j=1}^{i}{\rm sgn}(\beta(j))
=
\sum_{j=i+1}^{i^{\prime}}{\rm sgn}(\beta(j)).
\end{equation*}
Thus, 
\begin{equation*}
|S_{i^{\prime}} - S_i|
\le 
\sum_{j=i+1}^{i^{\prime}}|{\rm sgn}(\beta(j))|
\le i^{\prime} - i.
\end{equation*}
Furthermore, since $S_{M-1} = - {\rm sgn}(\beta(0))$, 
$\sum_{i \in [M-1]_0}{\rm sgn}(\beta(i)) = 0$.
Thus,  
\begin{equation*}
\sum_{j=i+1}^{i^{\prime}}{\rm sgn}(\beta(j))
= 
-\Big(
\sum_{j=0}^i{\rm sgn}(\beta(j))
+ 
\sum_{j=i^{\prime}+1}^{M-1}{\rm sgn}(\beta(j))
\Big).
\end{equation*}
This implies that  
\begin{equation*}
|S_{i^{\prime}} - S_i|
\le 
\sum_{j=0}^i|{\rm sgn}(\beta(j))|
+ 
\sum_{j=i^{\prime}+1}^{M-1}|{\rm sgn}(\beta(j))|
\le M - (i^{\prime} - i). 
\end{equation*}
Thus, 
\begin{equation*} 
|S_{i^{\prime}} - S_i| \le 
\min\{i^{\prime} - i, M - (i^{\prime} - i)\} 
\le (M/2). 
\end{equation*}
This implies that 
\begin{equation*}
\Big(\max_{i \in [M-1]_0}
S_i\Big)
- 
S^{\ast}
\le M/2. 
\end{equation*}
This completes the proof of (P1). 

{\bf (P2)} 
Let $z$ be an integer in $\mathbb{Z}$. 
Then for every integer $i \in \{0,2\}$, 
\begin{equation*}
\psi(z + \Delta_i) - \psi(z) = 
\psi(z) - \psi(z) = 0 = \omega_i.
\end{equation*}
Next, we consider $\Delta_{-1}$ and $\Delta_1$. 
First, we have 
\begin{equation*}
z + M \pm d \equiv 
{\bf inv}(z) \cdot d + M \pm d
\equiv
({\bf inv}(z) \pm 1)d
\pmod M.
\end{equation*}
Thus, we have 
\begin{equation*}
\begin{cases}
\psi(z + \Delta_{-1}) - \psi(z) 
=
S_{M-1}
- 
S_{0}
=
- {\rm sgn}(\beta(0)) \le \omega_{-1}
& \mbox{if ${\bf inv}(z) = 0$}\\
\psi(z + \Delta_{-1}) - \psi(z) 
=
S_{{\bf inv}(z) - 1}
- 
S_{{\bf inv}(z)}
=
-{\rm sgn}(\beta({\bf inv}(z))) \le \omega_{-1}
& \mbox{otherwise}. 
\end{cases}
\end{equation*}
Similarly, we have 
\begin{equation*}
\begin{cases}
\psi(z + \Delta_1) - \psi(z) 
=
S_{0}
- 
S_{M-1}
=
{\rm sgn}(\beta(0)) \le \omega_1
& \mbox{if ${\bf inv}(z) = M - 1$}\\
\psi(z + \Delta_1) - \psi(z) 
=
S_{{\bf inv}(z) + 1}
- 
S_{{\bf inv}(z)}
=
{\rm sgn}(\beta({\bf inv}(z)+1)) \le \omega_1
& \mbox{otherwise}. 
\end{cases}
\end{equation*}
This completes the proof of (P2). 

{\bf (P3)} 
Let $z$ be an integer in ${\cal D}$. 
First, we consider the case where 
$z \in {\cal D}_{k,i}$ 
for some integers $k \in [h]$ and 
$i \in [\Sigma_k]$
such that ${\bf B}_k$ is a positive block. 
Then in this case, there exists an
integer $j \in [{\bf o}_{k,i} - 1]_0$
such that 
$z = \xi(\mu_k(o^+_{k,i})) + j \cdot \Delta_1$. 
Then Claims~\ref{clm:moving-times-residue} and 
\ref{clm:cyclic-potential-increments} imply that 
\begin{equation*}
\begin{split}
\psi(z + \Delta_1) - \psi(z) 
& 
= 
\psi(\xi(\mu_k(o^+_{k,i})) + (j+1) \cdot \Delta_1) - \psi(\xi(\mu_k(o^+_{k,i})) + j \cdot \Delta_1) \\
& 
= 
\psi(\xi(\mu_k(o^+_{k,i}+j+1))) - \psi(\xi(\mu_k(o^+_{k,i}+j))) \\
& 
= 
\psi(\xi(\mu_k(o^+_{k,i}+j)+1)) - \psi(\xi(\mu_k(o^+_{k,i}+j))) \\
& =
{\rm sgn}(\beta(\mu_k(o^+_{k,i}+j)+1)). 
\end{split}
\end{equation*}
Since ${\bf B}_k$ is a positive block, 
${\rm sgn}(\beta(\mu_k(o^+_{k,i}+j)+1)) = 1 = \omega_1$. 

Next, we consider the case where 
$z \in {\cal D}_{k,i}$
for some integers $k \in [h]$ and 
$i \in [\Sigma_k]$
such that ${\bf B}_k$ is a 
negative block. 
There exists an 
integer $j \in [{\bf o}_{k,i} - 1]_0$
such that 
$z = \xi(\mu_k(o^+_{k,i})) + j \cdot \Delta_{-1}$. 
Then Claims~\ref{clm:moving-times-residue} and 
\ref{clm:cyclic-potential-increments} imply that 
\begin{equation*}
\begin{split}
\psi(z + \Delta_{-1}) - \psi(z) 
& 
= 
\psi(\xi(\mu_k(o^+_{k,i})) + (j+1) \cdot \Delta_{-1}) - \psi(\xi(\mu_k(o^+_{k,i})) + j \cdot \Delta_{-1}) \\
& 
= 
\psi(\xi(\mu_k(o^+_{k,i}+j+1))) - \psi(\xi(\mu_k(o^+_{k,i}+j))) \\
& 
= 
\psi(\xi(\mu_k(o^+_{k,i}+j) - 1)) - \psi(\xi(\mu_k(o^+_{k,i}+j))) \\
& =
- {\rm sgn}(\beta(\mu_k(o^+_{k,i}+j))). 
\end{split}
\end{equation*}
Since ${\bf B}_k$ is a negative block, 
$- {\rm sgn}(\beta(\mu_k(o^+_{k,i}+j))) = 1 = \omega_{-1}$. 

Third, we consider the case where 
$z \in {\cal D}_{k,i}^{+}$ 
for some integers $k \in [h]$ and 
$i \in [\Sigma_k]$.
Since $\psi(z) = \psi(z+M)$, 
\begin{equation*}
\psi(z + \Delta_2) - \psi(z) = 
\psi(z + M) - \psi(z) = \psi(z) - \psi(z) =
0 = \omega_2. 
\end{equation*}

Finally, we consider the case where 
$z \in {\cal U}$. 
In this case, 
\begin{equation*}
\psi(z + \Delta_0) - \psi(z) = 
\psi(z) - \psi(z) = 0 = \omega_0. 
\end{equation*}
This completes the proof of (P3). 

{\bf (P4)} 
Notice that 
(P3) implies that 
\begin{equation*}
\sum_{z \in {\cal D}}(\psi(z + \Delta_{\zeta(z)}) - \psi(z))
= 
\sum_{z \in {\cal D}}\omega_{\zeta(z)}. 
\end{equation*}
For each integer $i \in \{-1,0,1,2\}$, 
we define 
${\bf num}(i)$ as the number of integers $z \in {\cal D}$ 
such that 
$\zeta(z) = i$. 
Then 
\begin{equation*}
\sum_{z \in {\cal D}}\omega_{\zeta(z)}
= \sum_{i=-1}^2 {\bf num}(i) \cdot \omega_i
= {\bf num}(-1) + {\bf num}(1). 
\end{equation*}
Furthermore, \eqref{eq:moving-steps-total-height} implies that 
\begin{equation*}
{\bf num}(-1) + {\bf num}(1)
= 
\sum_{k \in [h]}\sum_{i \in [\Sigma_k]}{\bf o}_{k,i}
= T. 
\end{equation*}
Finally, 
since $\zeta$ is a canonical schedule, 
\begin{equation*}
\sum_{z \in {\cal D}}\psi(z + \Delta_{\zeta(z)})
= 
\sum_{z \in {\cal A}}\psi(z). 
\end{equation*}
These imply that 
$\psi({\cal A}) - \psi({\cal D}) = T$. 
This completes the proof of (P4). 

\bibliographystyle{plain}
\bibliography{min-cost_dynamic_flow_bib}

\end{document}